\documentclass[aps,reprint,physrev,superscriptaddress,nofootinbib,raggedbottom]{revtex4-2}
\usepackage{amsmath,amssymb}
\usepackage{pict2e}
\usepackage[hidelinks]{hyperref}
\newcommand{\dd}{\mathrm{d}}
\newcommand{\hc}{\mathrm{H.c.}}
\newcommand{\CP}{\mathsf{CP}}
\newcommand{\Z}{\mathbb{Z}}
\newcommand{\tr}{\operatorname{tr}}
\usepackage{xcolor}

\makeatletter
\def\ltx@make@current@footnote#1#2{%
  \csname c@#1\endcsname #2\relax
  \protected@edef\Hy@footnote@currentHref{\@currentHref-#1.#2}}
\makeatother

\begin{document}
\setcounter{secnumdepth}{2}

\hfill{KYUSHU-HET-397}

\title{Non-Invertible CP Symmetries in the Two-Higgs-Doublet Model}

\author{Hajime Otsuka}

\email{otsuka.hajime@phys.kyushu-u.ac.jp}
\affiliation{
Department of Physics, Kyushu University, 744 Motooka, Nishi-ku, Fukuoka 819-0395, Japan
}
\affiliation{
Quantum and Spacetime Research Institute (QuaSR), Kyushu University, 744 Motooka, Nishi-ku, Fukuoka 819-0395, Japan}

\begin{abstract}
We classify the quantum realizations of generalized CP in the
renormalizable two-Higgs-doublet model using finite topological walls
coupled to hypercharge flux. We first determine whether a given CP symmetry of the scalar potential and
Yukawa interactions survives as an ordinary quantum symmetry. If the transformation has no ordinary realization, we give necessary and sufficient conditions for a finite
wall to realize CP as a non-invertible symmetry. 
In particular, we demonstrate that at the hypercharge angle $\theta_Y=\pi/4$, a lepton-specific (Type-X) model
has two non-invertible CP symmetries. 
One exchanges the two Higgs vacua, whereas the other remains unbroken in each vacuum and forbids an electron electric dipole moment. 
The Witten effect induces an electric charge on a given magnetic probe in each vacuum. 
We find that $\theta_Y$ and the phases of the fermion mass determinants fix the sum of these two charges modulo the elementary charge $e$. 
At the minimum purely electromagnetic flux $6\pi/e$, the opposite
charges required by ordinary CP are absent from both vacua.
\end{abstract}
\maketitle

\setcounter{footnote}{0}
\renewcommand{\thefootnote}{\arabic{footnote}}

\section{Introduction}
\label{sec:introduction}

In the two-Higgs-doublet model (2HDM), a relative phase between the
neutral Higgs vacuum expectation values can break CP
spontaneously~\cite{Lee:1973iz}.\footnote{For a review of the 2HDM,
see, e.g., Ref.~\cite{Branco:2011iw}.} Since the two doublets carry
the same gauge charges, a generalized CP transformation can map each
doublet to a linear combination of $H_1^*$ and $H_2^*$. For example, a
vacuum can break canonical CP ($H_a\mapsto H_a^*$ for $a=1,2$) and
still preserve $(H_1,H_2)\mapsto(-H_1^*,H_2^*)$. 
Up to Higgs basis changes, the renormalizable scalar potential can have
six classes of symmetries, namely the Higgs-family symmetries $\Z_2$,
$U(1)$, and $SO(3)$ and the generalized CP symmetries CP1, CP2, and
CP3~\cite{Ivanov:2007de,Ferreira:2009wh}. 
The potential conserves CP if and only if there is a basis
in which all its couplings are real~\cite{Gunion:2005ja}. 
If all quarks are massive, CP2 cannot be extended to the Yukawa
sector, and the extension of CP3 is unique~\cite{Ferreira:2010bm}.

In the quantum theory, however, CP reverses the gauge theta terms, and
fermion rotations can change the path-integral measure. A generalized
CP symmetry of the Higgs potential and Yukawa interactions may
therefore fail to survive as an ordinary (invertible) symmetry. We ask whether such a symmetry can still forbid CP-odd Higgs and
dipole couplings.

Maxwell theory and massive quantum electrodynamics provide an example.
Time reversal sends $\theta$ to $-\theta$ and is therefore not an
ordinary symmetry unless $\theta\in\pi\Z$. For rational $\theta/\pi$,
it survives as a non-invertible symmetry~\cite{Choi:2022rfe}, and its
product with CPT is a non-invertible CP symmetry. This symmetry acts
through a three-dimensional wall. The fields on one side are the CP
transforms of those on the other, and a topological theory on the wall
absorbs the phase from the theta terms and the fermion
measure~\cite{Choi:2022jqy,Cordova:2022ieu,Choi:2022rfe}. On local
operators, the wall acts as ordinary CP. It annihilates states with
certain magnetic fluxes, however, and so has no inverse. In models with gauged quark flavor,
non-invertible Peccei-Quinn symmetries have also been used to protect the massless quark solution to the strong CP problem~\cite{Cordova:2024ypu} and to constrain Type-II Higgs alignment~\cite{Delgado:2024pcv}.\footnote{For
a different approach, see applications of non-invertible selection
rules to strong CP~\cite{Liang:2025dkm,Kobayashi:2025rpx}, Higgs
couplings~\cite{Hamada:2026sui}, dimension-six operators~\cite{Kobayashi:2026msq}, and generalized CP~\cite{Kobayashi:2025wty}.}

It was asked in Ref.~\cite{Choi:2022rfe} whether the Standard Model itself
could admit a non-invertible time-reversal or CP symmetry when the QCD
theta angle $\theta_3$ vanishes. 
For the gauge group $G_6=[SU(3)_c\times SU(2)_L\times U(1)_{6Y}]/\Z_6$,
we find that canonical CP in the Standard Model with real Yukawa couplings
admits a non-invertible wall at $\theta_3=0$ and $\theta_Y=\pi/4$, where
$\theta_Y$ is the hypercharge theta angle.\footnote{Throughout this paper, $\theta_3$
and $\theta_Y$ respectively denote the coefficients of the integer color and hypercharge
topological charges of $G_6$ in Eq.~\eqref{eq:top}.} 
Note that $\theta_Y$ drops out of perturbative scattering
amplitudes in flat spacetime around the trivial gauge background, but
it is not a redundant parameter. As with the QCD angle, anomalous chiral
rotations only move $\theta_Y$ into the phases of the Yukawa couplings. After
electroweak symmetry breaking, the combination of $\theta_Y$ with the
phases of the fermion mass determinants gives the electromagnetic theta
angle in each Higgs vacuum~\cite{Tong:2017oea,Brister:2025him}. Through
the Witten effect~\cite{Witten:1979ey}, this angle shifts the electric
charge of an external probe carrying magnetic flux. 
Since CP reverses electric charge, these induced charges test whether CP can act as an ordinary symmetry.
We assume that there are no dynamical hypercharge monopoles. To study how
CP acts on an external probe, we prescribe the magnetic flux through a
sphere surrounding it. In the example above, the $\Z_6$ quotient fixes the unit of
hypercharge flux. The other three global forms of the Standard Model
gauge group give different flux units~\cite{Tong:2017oea}.

In the 2HDM with three generations of quarks and leptons, we use the
hypercharge magnetic one-form symmetry to derive necessary and
sufficient conditions for a generalized CP symmetry of the Higgs
potential and Yukawa interactions to admit a finite CP wall coupled to
the bulk gauge fields only through hypercharge flux. For each of the
four global forms $G_k$ of the Standard Model gauge group
($k=1,2,3,6$), we combine the gauge theta angles with the color and
hypercharge phases of the fermion measure, which follow from the CP
transformation of the quark and charged-lepton mass determinants. This
gives a classification of the quantum realizations of generalized CP in
the renormalizable 2HDM for all four $G_k$ within this class of finite walls.

The second Higgs doublet allows two CP transformations that preserve
the same interactions to act differently on the vacuum. 
In the lepton-specific (Type-X) model, quarks couple to $H_2$ and
charged leptons to $H_1$~\cite{Aoki:2009ha}. For suitable couplings
with gauge group $G_6$ at $(\theta_3,\theta_Y)=(0,\pi/4)$, we find
that the model has two exact non-invertible CP symmetries and no
ordinary one. Canonical CP ($\CP_c$) exchanges the two Higgs vacua. On
local fields, the second symmetry ($\CP_X$) combines $\CP_c$ with a
sign reversal of $H_1$ and the three right-handed charged leptons. This
transformation leaves each vacuum invariant and forbids an electron
electric dipole moment (EDM). The lepton sign reversal also adds $\pi$
to the hypercharge angle shift under $\CP_X$. For an external probe with fixed electromagnetic flux, the Witten
effect~\cite{Witten:1979ey} implies that the $\CP_c$ shift fixes the
sum of the electric charges of the probe in the two vacua, and the
$\CP_X$ shift fixes twice its charge in each vacuum, both modulo $e$.

This paper is organized as follows. In Sec.~\ref{sec:quantumcp}, we
start from a CP transformation that preserves the Higgs potential and
Yukawa interactions and use the fermion measure and gauge theta terms
to decide whether it survives as ordinary CP or can be restored by a
wall coupled to hypercharge flux. Section~\ref{sec:charges} uses the fermion mass determinants and the
Witten effect to constrain the sum of the electric charges of one
magnetic probe in a vacuum and in its CP transform. 
In Sec.~\ref{sec:typex}, the Type-X model shows how CP can forbid an
electron EDM without ordinary CP. Then, we compare how the two
non-invertible CP symmetries act on the Higgs vacua and which magnetic
fluxes their walls transmit. Section~\ref{sec:ckmphase} presents a quark
Yukawa assignment in which a Higgs vacuum generates a physical
Cabibbo-Kobayashi-Maskawa (CKM) phase and the exact non-invertible CP
exchanges two vacua with opposite Jarlskog invariants.
Section~\ref{sec:conclusion} is devoted to the conclusion and discussion. 
In Appendix~\ref{app:measure}, the CP transformation of the fermion
measure, including the gravitational contribution, is presented. 
We also derive the charge
relation between CP-related Higgs vacua and show that both Type-X CP
walls survive at vanishing gravitational theta angle when three
right-handed neutrinos couple only to $H_2$ through a real Dirac Yukawa matrix.
Finally, Appendix~\ref{app:walls} proves that a finite wall can cancel a
hypercharge angle shift $2\pi\rho$ only for rational $\rho$ and
determines which magnetic probes cross the wall without leaving an
excitation.

\section{Quantum classification of generalized CP}
\label{sec:quantumcp}

We consider two Higgs doublets coupled to the three generations of
Standard Model quarks and leptons. A generalized CP transformation
acts on the doublets as $H_a(x)\mapsto X_{ab}H_b^*(x_P)$ with a unitary matrix $X$ and $x_P=(t,-\mathbf x)$. On fermions, it includes a generation rotation $W_f$ for each left-handed doublet ($f=Q,L$) and
right-handed singlet ($f=u,d,e$). For each $X$ that leaves the
renormalizable potential invariant, we include all choices of $W_f$
that preserve the Yukawa interactions under CP.

We first focus on the Standard Model gauge group:
\begin{align}
G_6=[SU(3)_c\times SU(2)_L\times U(1)_{6Y}]/\Z_6 ,
\label{eq:group}
\end{align}
where the charges $6Y$ are integers and the common $\Z_6$ center acts
trivially on matter. For the hypercharge gauge field $B$ with coupling $g'$, we set $A=g'B$. 
Then, a field of hypercharge $Y$ couples to $YA$, with the normalization in
which right-handed charged leptons have $Y=-1$. The flux through a sphere surrounding an external
probe is 
\begin{align}
    \int_{S^2}F=2\pi m,
\end{align}
with $F=\dd A$. In $G_6$, the minimal
value $m=1$ requires color and weak magnetic flux because of the
$\Z_6$ center~\cite{Tong:2017oea}. Without dynamical hypercharge
monopoles, the Bianchi identity $\dd F=0$ keeps $m$ constant under
deformations of $S^2$ that do not cross a magnetic probe, and this
conserved flux defines the magnetic one-form
symmetry~\cite{Gaiotto:2014kfa}.

For $H_a^+=0$, let $z_a$ denote arbitrary constant values of the
neutral Higgs fields $H_a^0$. The $3\times3$ Yukawa matrices $Y_a^f$
give $M_{d,e}(z)=\sum_a z_aY_a^{d,e}$ and $M_u(z)=\sum_a z_a^*Y_a^u$.
We require a common $z$ for which all three matrices have rank three,
so that all charged fermions can be massive. The determinants
\begin{align}
F_u=(\det M_u)^*,\quad F_d=\det M_d,\quad F_e=\det M_e
\label{eq:polynomials}
\end{align}
are homogeneous cubics in $z_1$ and $z_2$. We take the complex
conjugate in $F_u$ because $M_u(z)$ depends on $z_a^*$.

On the fermions, classical CP requires
\begin{align}
M_u(Xz^*)&=W_Q\,M_u(z)^*\,W_u^\dagger,
\nonumber\\
M_d(Xz^*)&=W_Q\,M_d(z)^*\,W_d^\dagger,
\label{eq:masscp}\\
M_e(Xz^*)&=W_L\,M_e(z)^*\,W_e^\dagger,
\nonumber
\end{align}
entry by entry for every $z$. One set of fermion rotations $(W_Q,W_L,W_u,W_d,W_e)$ must satisfy all three
matrix equations. 
Taking determinants
gives
\begin{align}
F_f(Xz^*)=\xi_f F_f(z)^*,\qquad f=u,d,e ,
\label{eq:phases}
\end{align}
where 
\begin{align}
\xi_u=E_u/E_Q,
\quad
\xi_d=E_Q/E_d,
\quad
\xi_e=E_L/E_e,
\end{align}
with $E_f=\det W_f$. For any $z$ with $F_f(z)\ne0$, the ratio
$F_f(Xz^*)/F_f(z)^*$ fixes $\xi_f$ independently of the fermion
rotations realizing $X$.

Applying Eq.~\eqref{eq:phases} twice cancels $\xi_f$ and gives
$F_f(XX^*z)=F_f(z)$. In a suitable basis for the two Higgs doublets,
$X$ takes the form~\cite{Ecker:1987qp,Ferreira:2009wh}
\begin{align*}
X=R(\vartheta)=
\begin{pmatrix}
 \cos\vartheta & \sin\vartheta\\
 -\sin\vartheta & \cos\vartheta
\end{pmatrix},
\qquad 0\leq\vartheta\leq\pi/2 .
\end{align*}
Since $R(\vartheta)$ is real, $XX^*=R(\vartheta)^2=R(2\vartheta)$.
For CP1 ($\vartheta=0$), this imposes no further condition on the
determinants. 
For CP2 ($\vartheta=\pi/2$), it requires $F_f(-z)=F_f(z)$. A nonzero
cubic cannot satisfy this, so CP2 is excluded.

For CP3 ($0<\vartheta<\pi/2$), it is convenient to define
$w_\pm=(z_1\mp i z_2)/\sqrt{2}$, which transform as
$w_\pm\mapsto e^{\pm 2i\vartheta}w_\pm$ under $R(2\vartheta)$. 
Under $R(2\vartheta)$, the monomials $w_+^3$, $w_+^2w_-$, $w_+w_-^2$,
and $w_-^3$ are multiplied by $e^{6i\vartheta}$, $e^{2i\vartheta}$,
$e^{-2i\vartheta}$, and $e^{-6i\vartheta}$, respectively. A nonzero cubic $F_f$ is a
combination of these monomials, and $F_f(R(2\vartheta)z)=F_f(z)$ holds
for all $z$ only if each monomial with a nonzero coefficient has phase
one. Since $e^{\pm2i\vartheta}\neq1$ for $0<\vartheta<\pi/2$, the
coefficients of $w_+^2w_-$ and $w_+w_-^2$ vanish. The condition
$e^{\pm6i\vartheta}=1$ gives $\vartheta\in(\pi/3)\Z$, and the only CP3
solution is $\vartheta=\pi/3$. This determinant condition is necessary
but not sufficient. For CP1 and for CP3 at $\vartheta=\pi/3$, the
Yukawa matrices themselves have to satisfy
Eq.~\eqref{eq:masscp}~\cite{Ferreira:2010bm}.

In the quantum theory, the fermion rotations $W_f$ can change the
path-integral measure~\cite{Fujikawa:1979ay}. 
The Dirac index $I_f$ determines the power of $\det W_f$ in the measure.
For one generation of the multiplet $f$, this index counts the
positive-chirality zero modes minus the negative-chirality zero modes.
Table~\ref{tab:indices} gives the coefficients of $C_3$, $C_2$, $\nu$, and $\widehat A$ in $I_f$, where $C_3$ and $C_2$ denote the color and
weak instanton numbers, respectively. Their definitions in Eq.~\eqref{eq:chern} also
apply when hypercharge flux is present. The hypercharge contribution is
proportional to $\nu=\int F\wedge F/(8\pi^2)$. The gravitational index
$\widehat A$ is the Dirac index of a gauge singlet and vanishes in flat
spacetime. 
Its coefficient in the topological
action is the gravitational theta angle $\theta_{\mathrm{grav}}$
(see Eq.~\eqref{eq:top}). 
The last column of Table~\ref{tab:indices} counts the color and weak components of each multiplet. For example, $Q_L$ with three
colors and two weak components contributes $6\widehat A$ to $I_Q$.
\begin{table}[!htbp]
\caption{Coefficients of the four topological charges in
the one-generation fermion index. For example,
$I_Q=-2C_3-3C_2+3\nu+6\widehat A$. The last column counts the
color and weak components of each multiplet.}
\label{tab:indices}
\centering
\begin{tabular*}{\columnwidth}{@{\extracolsep{\fill}}lrrrr@{}}
\hline\hline
Multiplet & $C_3$ & $C_2$ & $\nu$ & $\widehat A$\\
\hline
$Q_L$ & $-2$ & $-3$ & $3$ & $6$\\
$u_R$ & $-1$ & $0$  & $2$ & $3$\\
$d_R$ & $-1$ & $0$  & $1$ & $3$\\
$L_L$ & $0$  & $-1$ & $1$ & $2$\\
$e_R$ & $0$  & $0$  & $1$ & $1$\\
\hline\hline
\end{tabular*}
\end{table}

Nonzero Dirac modes cancel in pairs. For each zero mode, the
three generations transform together, giving one factor of
$E_f=\det W_f$ or its inverse. 
Since left- and right-handed multiplets
contribute with opposite exponents, the Jacobian is of the form:
\begin{align*}
J_W=\frac{E_Q^{I_Q}E_L^{I_L}}{E_u^{I_u}E_d^{I_d}E_e^{I_e}} .
\end{align*}
The $C_3$ terms in the quark indices give
$(E_uE_d/E_Q^2)^{C_3}=(\xi_u/\xi_d)^{C_3}$.
The $\nu$ terms in all five indices give
$\bigl(E_Q^3E_L/(E_u^2E_dE_e)\bigr)^\nu
=(\xi_d\xi_e/\xi_u^2)^\nu$. 

The Yukawa interactions conserve lepton and baryon number. For a fixed
$X$, we can therefore replace
\begin{align*}
W_{L,e}\to e^{i\theta_L}W_{L,e},\qquad
W_{Q,u,d}\to e^{i\theta_B/3}W_{Q,u,d}
\end{align*}
without changing the Yukawa interactions. These phases drop out of
$\xi_f$. For three generations, Table~\ref{tab:indices} shows that
they multiply $J_W$ by
$e^{3i\theta_L\widehat A-3i(\theta_L+\theta_B)C_2}$. Each lepton
generation contributes $2-1=1$ to the coefficient of $\widehat A$,
from the two weak components of $L_L$ and the single $e_R$. The quark
contribution $6-3-3=0$ vanishes. A suitable $\theta_L$ thus cancels
the gravitational phase. It also changes the weak phase, and $\theta_B$
removes this remainder without affecting the $\widehat A$ term.

Charge conjugation sends $F$ to $-F$ and the color field strength to
minus its transpose. Under these replacements, $F\wedge F$ and the
quadratic traces in Eq.~\eqref{eq:chern} do not change. Since parity
reverses the orientation of spacetime, CP flips the signs of $C_3$ and
$\nu$. At fixed $\theta_3$ and $\theta_Y$, the theta terms give the
weight ratio
\begin{align*}
\frac{e^{i[\theta_3(-C_3)+\theta_Y(-\nu)]}}
     {e^{i(\theta_3 C_3+\theta_Y\nu)}}
= e^{-2i(\theta_3 C_3+\theta_Y\nu)} .
\end{align*}
The reflection also exchanges the two chiralities of the Dirac zero
modes. Each $I_f$ changes sign, and on the CP-transformed background
the Jacobian becomes
\begin{align*}
\left.J_W\right|_{I_f\to -I_f}
=\frac{E_Q^{-I_Q}E_L^{-I_L}}
       {E_u^{-I_u}E_d^{-I_d}E_e^{-I_e}}
=J_W^{-1}.
\end{align*}

With the gravitational and weak phases removed, only the color and
hypercharge factors are left. For the original and CP-transformed
path-integral weights $\mathcal W$ and $\mathcal W_{\rm CP}$, the theta
terms and the fermion measure give
\begin{align*}
\frac{\mathcal W_{\rm CP}}{\mathcal W}
&=e^{-2i(\theta_3 C_3+\theta_Y\nu)}
  \left(\frac{\xi_u}{\xi_d}\right)^{-C_3}
  \left(\frac{\xi_d\xi_e}{\xi_u^2}\right)^{-\nu}\\
&=\Omega_3^{-C_3}\Omega_Y^{-\nu},
\end{align*}
where the two CP phases are
\begin{align}
\Omega_3=e^{2i\theta_3}\frac{\xi_u}{\xi_d},\qquad
\Omega_Y=e^{2i\theta_Y}\frac{\xi_d\xi_e}{\xi_u^2}.
\label{eq:invariants}
\end{align}
The two phases are basis independent. A fermion basis change
$f'=V_f f$ replaces $W_f$ by $V_fW_fV_f^T$ and multiplies $E_f$ by
$(\det V_f)^2$. This factor cancels the shift of the theta angles from
the measure. For a Higgs basis change $H'=UH$, we have $X'=UXU^T$ and
$F'_f(Uz)=F_f(z)$, and Eq.~\eqref{eq:phases} returns the original
$\xi_f$.

We denote by $G_k$ the group obtained by replacing the $\Z_6$ in
Eq.~\eqref{eq:group} with its subgroup $\Z_k$
($k=1,2,3,6$)~\cite{Tong:2017oea} and set $r=6/k$. 
The flux unit is $2\pi r$,
so the hypercharge angle $\theta_{Y,k}$ multiplies the integer
$\nu_r=\nu/r^2$. The color phase in Eq.~\eqref{eq:invariants} is the
same for all four groups. The hypercharge phase is
\begin{align}
\Omega_{Y,k}=e^{2i\theta_{Y,k}}
  \left(\frac{\xi_d\xi_e}{\xi_u^2}\right)^{r^2}.
\label{eq:othergroups}
\end{align}
For $G_6$, $\theta_{Y,6}=\theta_Y$ and $\Omega_{Y,6}=\Omega_Y$.
Appendix~\ref{app:measure} derives these phases on a closed spin
four-manifold.

\subsection{Ordinary and non-invertible CP}
\label{sec:cpwall}

Let us consider a closed, oriented four-dimensional spin manifold. As discussed before, CP multiplies the
path-integral weight of a gauge background by the phase
$\Omega_3^{-C_3}\Omega_{Y,k}^{-\nu_r}$. If this phase equals $1$ for
every gauge background, $X$ survives as an ordinary CP symmetry.

Suppose $\Omega_3=1$, but the hypercharge phase $\Omega_{Y,k}$ is
nontrivial. We introduce a three-dimensional interface, called a \textit{CP wall},
that implements the generalized CP transformation on all bulk fields,
with $X$ acting on the two Higgs doublets and $W_f$ on the three
generations of each fermion multiplet $f$.  Moving the wall
applies CP to the region it sweeps out, so we seek a theory on the
wall whose contribution to the path-integral weight cancels the phase
from that region. Without dynamical hypercharge monopoles, hypercharge magnetic flux is
conserved~\cite{Gaiotto:2014kfa}, and the extra
three-dimensional topological theory on the wall couples only to this
flux.

We first consider $G_6$, where one unit of hypercharge flux is $2\pi$.
The phase $\Omega_Y=e^{2\pi i\rho}$ fixes $\rho$ modulo one. For a
rational shift, we write $\rho\equiv p/N\pmod 1$ with coprime integers
$p$ and $N>0$, and take $p=0$ and $N=1$ when $\Omega_Y=1$. On the wall
$M_3$, we introduce two compact $U(1)$ gauge fields $\hat{a}$ and
$\hat{b}$ with the action~\cite{Choi:2022jqy,Hsin:2018vcg,Choi:2022rfe}
\begin{align}
S_{M_3}=\frac{1}{4\pi}\int_{M_3}
\big(2N \hat{a}\wedge\dd \hat{b}-pN \hat{b}\wedge\dd \hat{b}+2\hat{a}\wedge F\big).
\label{eq:wall}
\end{align}
The last term couples $\hat{a}$ to the hypercharge field strength
$F=\dd A$. Varying $\hat{a}$ gives $N\dd \hat{b}=-F$, so locally
$\hat{b}=-A/N$. 
With this solution, the two terms containing $\hat{a}$ cancel, and
Eq.~\eqref{eq:wall} reduces to the local response of the
wall,\footnote{The $2\times2$ Chern-Simons matrix of $\hat{a}$ and
$\hat{b}$ has determinant $-N^2<0$, so its two eigenvalues have
opposite signs. The chiral central charge is then $c_-=1-1=0$. The
wall therefore has no framing anomaly, and any gravitational phase is
a quantized counterterm (for more details, see Appendix~\ref{app:gravitational-phase}). For
odd $pN$, the $\hat{b}\wedge\dd\hat{b}$ term has odd level $-pN$ and
makes the wall theory a spin topological quantum field theory~\cite{Seiberg:2016rsg}. Its
partition function depends on the spin structure that the bulk
spacetime induces on the wall.}
\begin{align}
S_{M_3}^{\mathrm{loc}}=-\frac{p}{4\pi N}\int_{M_3} A\wedge\dd A,
\label{eq:localM3}
\end{align}
but this solution holds only locally. 
On a closed surface $\Sigma$ in the wall, integrating $N\dd\hat{b}=-F$ gives
\begin{align}
Nn_{\hat{b}}=-m,\qquad
n_{\hat{b}}=\int_\Sigma\frac{\dd\hat{b}}{2\pi}\in\Z ,
\label{eq:fluxconstraint}
\end{align}
where $m=\int_\Sigma F/(2\pi)$ is the hypercharge flux through $\Sigma$
and $n_{\hat{b}}$ is an integer because $\hat{b}$ is a compact $U(1)$
gauge field. For one unit of flux, Eq.~\eqref{eq:fluxconstraint}
requires $n_{\hat{b}}=-1/N$, which is impossible for $N>1$. The dynamical
fields $\hat{a}$ and $\hat{b}$ in Eq.~\eqref{eq:wall} impose this
restriction. If we write $\rho=p/N+s$ with $s\in\Z$, the additional
shift $2\pi s$ is canceled by adding the Chern-Simons term
$-s\int_{M_3}A\wedge\dd A/(4\pi)$ on the wall, and the local response
becomes
\begin{align}
S_{M_3}^{\mathrm{loc}}
&=-\frac{1}{4\pi}\Bigl(\frac{p}{N}+s\Bigr)\int_{M_3}A\wedge\dd A
\notag\\
&=-\frac{\rho}{4\pi}\int_{M_3}A\wedge\dd A .
\label{eq:localrho}
\end{align}

Let $M_3$ and $M_3'$ bound the region $\mathcal V$ swept out by the
wall, with $\partial\mathcal V=M_3-M_3'$, and set
$\nu_{\mathcal V}=\int_{\mathcal V}F\wedge F/(8\pi^2)$. 
On this region, CP leaves the bulk phase
$e^{-2\pi i\rho\nu_{\mathcal V}}$. For the local response in
Eq.~\eqref{eq:localrho}, Stokes' theorem gives
$S_{M_3'}^{\mathrm{loc}}-S_{M_3}^{\mathrm{loc}}=+2\pi\rho\nu_{\mathcal V}$.
The two contributions cancel in the path-integral weight:
\begin{align*}
\underbrace{e^{-2\pi i\rho\nu_{\mathcal V}}}_{\text{from the bulk}}
\;\underbrace{e^{+2\pi i\rho\nu_{\mathcal V}}}_{\text{from the wall}}
=1 .
\end{align*}
The wall can be deformed without changing correlation functions as
long as it crosses no operator, so it is a topological CP wall. In
Lorentzian spacetime, ordinary CP is unitary and time reversal is
antiunitary. Adding the wall theory preserves the linear action of CP
on quantum states, and composing this wall with the antiunitary CPT operator gives an
antilinear non-invertible time-reversal symmetry, of the type
constructed for Maxwell theory in Ref.~\cite{Choi:2022rfe}.

The same action shows why the wall has no inverse for $N>1$. Take
$M_3=S^2\times S^1$ and let $\int_{S^2}F=2\pi m$. The wall flux
$n_{\hat{b}}=\int_{S^2}\dd \hat{b}/(2\pi)$ is an integer because
$\hat{b}$ is compact. The part of the action depending on
$\alpha=\oint_{S^1}\hat{a}$ is $\alpha(Nn_{\hat{b}}+m)$, and
integrating over $\alpha$ with no wall excitation gives\footnote{A
wall excitation with charge $q_{\hat{a}}\in\Z$ under the gauge field
$\hat{a}$ contributes
$e^{iq_{\hat{a}}\oint_{S^1}\hat{a}}=e^{iq_{\hat{a}}\alpha}$ when its
worldline wraps $S^1$ once. The integral over $\alpha$ then imposes
$Nn_{\hat{b}}+m+q_{\hat{a}}=0$.}
\begin{align}
\int_0^{2\pi}\frac{\dd\alpha}{2\pi}\,e^{i\alpha(Nn_{\hat{b}}+m)}
=\delta_{Nn_{\hat{b}}+m,0}.
\label{eq:flux}
\end{align}
If $m=N\ell$ with $\ell\in\Z$, then $n_{\hat{b}}=-\ell$ and the other
field equation $\dd \hat{a}=p\,\dd \hat{b}$ also yields an integer
flux. For $m=1$, however, the required $n_{\hat{b}}=-1/N$ is not an
integer, so the wall annihilates the unit-flux state and has no
inverse.\footnote{Equivalently, the wall followed by its adjoint acts on a state of flux
$m$ as the average $\frac1N\sum_{j=0}^{N-1}e^{2\pi ijm/N}$ over the
magnetic $\Z_N$ transformations~\cite{Choi:2022rfe,Choi:2022jqy}. This
average equals one for $N\mid m$ and zero otherwise.} 
Local Higgs and dipole operators carry no magnetic flux, so
their couplings obey the usual CP constraints.

For $G_k$, one flux unit is $2\pi r$ with $r=6/k$~\cite{Tong:2017oea},
and replacing $F$ by $F/r$ in Eq.~\eqref{eq:wall} gives the same
cancellation for $\Omega_{Y,k}=e^{2\pi i\rho}$. One can also consider
any unitary three-dimensional wall theory with compact $U(1)$ gauge
invariance. Counting wall excitations modulo particles created locally
on the wall (so that, for example, charges $1/4$ and $5/4$ are
equivalent), we call the wall finite if only finitely many excitation
types exist. 
Appendix~\ref{app:walls} shows that a finite wall can cancel the
hypercharge shift only for rational $\rho$ and that, for $N>1$, every
such wall annihilates the unit-flux state.

The color phase imposes an independent condition because CP maps a QCD
instanton with $C_3=1$ and $F=0$ to an anti-instanton with relative
weight $\Omega_3^{-1}$. Since a wall coupled only to hypercharge
cannot change this weight, the instanton vertex~\cite{tHooft:1976rip}
breaks CP for any choice of $W_f$ realizing $X$ whenever
$\Omega_3\ne 1$. Fundamental quarks screen the electric color-center
charge, so no electric color one-form symmetry is available to cancel
$\Omega_3$. Around the Dirac string of a magnetic probe, the color
part of the gauge transformation in $G_3$ and $G_6$ can end at a
nontrivial element of the $\Z_3$ center of $SU(3)_c$, but the quotient
fixes this element once the hypercharge flux is specified. In $G_1$
and $G_2$, $SU(3)_c$ is a direct factor, so the color transformation
must return to the identity. None of the four gauge groups therefore
has an independent magnetic one-form symmetry from the color
center~\cite{Gaiotto:2014kfa,Tong:2017oea}. Appendix~\ref{app:measure}
also explains why a local color Chern-Simons term leaves the instanton
phase unchanged. Once the weak and gravitational phases are canceled,
a background with $C_3=0$ and $\nu_r=1$ measures the remaining phase
$\Omega_{Y,k}^{-1}$ from Eq.~\eqref{eq:jac}.

Under these assumptions, $X$ admits a finite topological CP wall if
and only if\footnote{When $\Omega_3=1$, CP can still shift the color angle by
$2\pi k_{\mathrm{CS}}$ with $k_{\mathrm{CS}}\in\Z$. The CP wall then
contains an invertible color Chern-Simons term at level
$k_{\mathrm{CS}}$ that compensates this shift. This term adds no
degrees of freedom on the wall. See Appendix~\ref{app:fermion-measure}
for details.}
\begin{align}
\Omega_3=1,\qquad
\bigl(\Omega_{Y,k}\bigr)^N=1,
\label{eq:quantumcpcondition}
\end{align}
for some integer $N\geq 1$. 
When $N=1$, ordinary CP exists, and for
$N>1$ the wall in Eq.~\eqref{eq:wall} realizes a non-invertible CP
symmetry. Table~\ref{tab:quantumcp} summarizes the possibilities.

Our classification applies on closed, oriented spin four-manifolds.
Extending these CP walls to unorientable spacetimes and analyzing
possible global anomalies on such backgrounds are left for future
study.

If the scalar potential and Yukawa interactions preserve CP3 at
$\vartheta=\pi/3$, Eq.~\eqref{eq:quantumcpcondition} determines
whether this symmetry survives as an ordinary CP symmetry or can be
realized by a finite CP wall. The softly broken CP3 model of
Ref.~\cite{Ferreira:2010bm} reproduces the quark masses and mixing
angles, but its numerical fit yields $|J|\simeq 6\times 10^{-8}$,
which is much smaller than the experimental value of about
$3\times 10^{-5}$~\cite{ParticleDataGroup:2024cfk}. In the following
sections, we focus on CP1 to illustrate the quantum classification.

\begin{table}[!htb]
\caption{Quantum CP for each symmetry $H\mapsto XH^*$ of the scalar potential
that preserves the Yukawa interactions for some $W_f$. 
For each $G_k$, the hypercharge shift is $2\pi\rho$ with
$\Omega_{Y,k}=e^{2\pi i\rho}$. 
For a rational shift, $\rho\equiv p/N\pmod 1$, where $p$ and $N$
are coprime integers and $N>0$. In the second
row, the wall annihilates unit flux by Eq.~\eqref{eq:flux}.}
\label{tab:quantumcp}
\centering
\begin{tabular*}{\columnwidth}{@{\extracolsep{\fill}}lll@{}}
\hline\hline
Color phase & $\rho$ modulo one & Realization for $X$\\
\hline
$\Omega_3=1$ & $\rho\equiv0$ & Ordinary CP\\
$\Omega_3=1$ & $\rho\equiv p/N$, $N>1$ & Non-invertible CP\\
$\Omega_3=1$ & $\rho$ irrational & No finite magnetic wall\\
$\Omega_3\ne1$ & Any $\rho$ & Broken by a color instanton\\
\hline\hline
\end{tabular*}
\end{table}

\subsection{The internal symmetry relating two CP transformations}
\label{sec:relativecp}

Suppose two generalized CP transformations preserve the same scalar
potential and Yukawa interactions and act on the Higgs doublets as
$H_a(x)\mapsto X_{ab}H_b^*(x_P)$ and
$H_a(x)\mapsto X'_{ab}H_b^*(x_P)$. We define a unitary transformation
$g$ so that the first CP transformation followed by $g$ reproduces the
second. Since both CP transformations leave the classical
interactions invariant, $g$ is an internal symmetry of the classical
theory. On the Higgs doublets, $gX=X'$ gives $g=X'X^\dagger$, so $g$
acts at $x$ as $H_a(x)\mapsto (X'X^\dagger)_{ab}H_b(x)$.

Let $\xi_f$ and $\xi'_f$ be the determinant phases for $X$ and $X'$ in
Eq.~\eqref{eq:phases}. Since $gXz^*=X'z^*$, the same equation gives
\begin{align*}
F_f(gXz^*)=\xi'_f F_f(z)^*
          =\frac{\xi'_f}{\xi_f}F_f(Xz^*) .
\end{align*}
As $z$ varies, $Xz^*$ covers all Higgs configurations, and $g$
therefore multiplies each $F_f$ by $\xi'_f/\xi_f$. At fixed $\theta_3$
and $\theta_{Y,k}$, the factors $e^{2i\theta_3}$ and
$e^{2i\theta_{Y,k}}$ in Eqs.~\eqref{eq:invariants}
and~\eqref{eq:othergroups} cancel in the ratios
\begin{align}
\frac{\Omega_3(X')}{\Omega_3(X)}
 &=\frac{\xi'_u}{\xi_u}\frac{\xi_d}{\xi'_d},\notag\\
\frac{\Omega_{Y,k}(X')}{\Omega_{Y,k}(X)}
 &=\left[
     \frac{\xi'_d}{\xi_d}\frac{\xi'_e}{\xi_e}
     \left(\frac{\xi_u}{\xi'_u}\right)^2
   \right]^{r^2}.
\label{eq:relativecp}
\end{align}
By Eq.~\eqref{eq:jac}, $g$ changes the fermion measure by the color
ratio in a unit QCD instanton. In a background with $\nu_r=1$ and no
color, weak, or gravitational charge, the remaining change is the hypercharge
ratio.

Let $e^{i\alpha}g$ denote $g$ followed by the hypercharge rotation
$H_a\mapsto e^{i\alpha}H_a$. Each $F_f$ is cubic in the neutral Higgs
fields, so this replacement multiplies $\xi'_f/\xi_f$ by the common
factor $e^{3i\alpha}$ for $f=u,d,e$. The exponents of $\xi'_f/\xi_f$
sum to zero in both ratios of Eq.~\eqref{eq:relativecp}, and the factor
$e^{3i\alpha}$ drops out. 
Suppose $g$ generates a classical $\Z_2$ symmetry. We can choose the
phase $\alpha$ so that $g^2=\mathbf1_2$ on the Higgs doublets, which
implies $(\xi'_f/\xi_f)^2=1$. If $g$ changes the sign of only one of
$F_u$ and $F_d$, Eq.~\eqref{eq:relativecp} gives
$\Omega_3(X')=-\Omega_3(X)$. When $\Omega_3(X)=1$, the second CP
transformation then has $\Omega_3(X')=-1$ and reverses the sign of the
QCD instanton amplitude. If instead $\Omega_3(X)=\Omega_3(X')=1$, the
ratio $\Omega_{Y,k}(X')/\Omega_{Y,k}(X)=\pm 1$ is the mixed
$\Z_2$-$[U(1)_Y]^2$ anomaly in the flux unit of $G_k$. 
The two CP transformations shift 
$\theta_{Y,k}$  by equal amounts modulo $2\pi$ when this ratio is $+1$, and
differ by $\pi$ modulo $2\pi$ when it is $-1$. Since $g$ does not act
on the gauge fields, the phase $e^{i\theta_{Y,k}\nu_r}$ from the theta
term is unchanged. 
If the fermion measure
changes only by $(-1)^{\nu_r}=e^{i\pi\nu_r}$, this phase is
independent of $\theta_{Y,k}$ and is canceled by the wall in
Eq.~\eqref{eq:wall} with $p=1$, $N=2$, and $F\to F/r$.

For the $SU(2)_L$ instanton, each left-handed weak doublet has one
fermion zero mode~\cite{tHooft:1976rip}. If $g$ reverses $n_Q$
generations of $Q_L$ and $n_L$ generations of $L_L$, the instanton
vertex changes by $(-1)^{3n_Q+n_L}$ because $Q_L$ comes in three
colors. To remove a factor of $-1$, we multiply $g$ by the
transformation that reverses $Q_L$, $u_R$, and $d_R$ and acts trivially
on the Higgs doublets. The weak singlets $u_R$ and $d_R$ have no zero
modes in this background. Three generations of the color-triplet $Q_L$
give nine zero modes and the factor $(-1)^9=-1$. Each quark Yukawa term
contains one $\bar Q_L$ and one right-handed quark. The overall quark
sign therefore cancels in these terms, in $E_u/E_Q$ and $E_Q/E_d$, and
in the ratios of Eq.~\eqref{eq:relativecp}. The combined transformation
squares to $1$ on the fermions because the two factors commute.
Equation~\eqref{eq:fullsign} in Appendix~\ref{app:measure} lists the
contribution of each multiplet.

In Eq.~\eqref{eq:relativecp}, the hypercharge ratio is the anomaly of
$g$ and gives the difference between the hypercharge shifts of $X$ and
$X'$. In the Type-X model of Sec.~\ref{sec:typex}, $g$ acts on the
fermions only through the three right-handed charged leptons. They are
weak singlets, and the extra quark transformation is not needed. In
$G_6$, their measure changes sign at $\nu=1$. The two hypercharge
shifts therefore differ by $\pi$ modulo $2\pi$.

\section{Electric charge in CP-related Higgs vacua}
\label{sec:charges}

We use $G_6$ throughout this section, with $\theta_Y=\theta_{Y,6}$. 
Reference~\cite{Alonso:2026vnr} used the Witten effect to determine the
dyonic charge lattices for the four global forms of the Standard Model
gauge group. In the 2HDM, we compare the electric charges of the same
external probe carrying only electromagnetic flux in a Higgs vacuum
and in its image under CP. The CP phases derived in
Sec.~\ref{sec:quantumcp} from the gauge theta terms and the fermion
measure fix the sum of these charges modulo the elementary charge $e$. 
At an electrically neutral vacuum, $z_a=\langle H_a^0\rangle
=v_ae^{i\phi_a}/\sqrt2$, we assume all charged fermions are massive and define $\beta_f(z)=\arg\det M_f(z)$ for $f=u,d,e$. 
The unbroken gauge group is $[SU(3)_c\times U(1)_{\rm em}]/\Z_3$~\cite{Tong:2017oea}. 
After electroweak symmetry breaking, the hypercharge field $B$
is a linear combination of the photon field $A_{\rm em}$ and the neutral
weak boson field $Z$,
\begin{align*}
B=\cos\theta_W A_{\rm em}-\sin\theta_W Z .
\end{align*}
Here $\theta_W$ is the weak mixing angle. The electron has charge $-e$
with $e=g'\cos\theta_W>0$. For a purely electromagnetic background, we
set $Z$ and the charged weak boson fields $W^\pm$ to zero. 
The hypercharge field strength then reduces to
$F=\dd(g'B)=eF^{\mathrm{em}}$, where
$F^{\mathrm{em}}=\dd A_{\mathrm{em}}$ is the electromagnetic field
strength. Redefining the right-handed fermion fields as
$f_R=U_f f_R^{\mathrm{new}}$ with $\det U_f=e^{-i\beta_f}$ sets
$\det(M_f U_f)=|\det M_f|$ and multiplies the path-integral measure by
$(\det U_f)^{-I_f}=e^{i\beta_f I_f}$. In flat spacetime, the Dirac
indices $I_f$ in an electromagnetic background are proportional to the
squared electric charges, and including the three quark colors gives
\begin{align*}
(I_u,I_d,I_e)=\nu\big(3(\tfrac23)^2,\,3(-\tfrac13)^2,\,(-1)^2\big)
=\nu\big(\tfrac43,\tfrac13,1\big).
\end{align*}
Appendix~\ref{app:vacuum-angles} shows that $C_2=0$ in a purely
electromagnetic background, so the weak vacuum angle $\theta_2$ does
not contribute to $\theta_{\mathrm{em}}$. 
At $\theta_3=0$, the weight
$e^{i\theta_Y\nu}\prod_f e^{i\beta_f I_f}=e^{i\theta_{\rm em}(z)\nu}$
gives the electromagnetic angle above the QCD confinement scale,\footnote{See also
Ref.~\cite{Brister:2025him}. 
At $\bar\theta_3=\theta_3-\beta_u-\beta_d=\pi$,
the orientation of the light-quark condensate can shift the low-energy
electromagnetic angle through its anomalous coupling to photons~\cite{GrillidiCortona:2015jxo}.
For some quark masses, the condensate spontaneously breaks CP at this angle
(the Dashen phase)~\cite{DiVecchia:2017xpu}.}
\begin{align}
\theta_{\rm em}(z)=\theta_Y+\tfrac43\beta_u(z)+\tfrac13\beta_d(z)+\beta_e(z).
\label{eq:em}
\end{align}

For $m=e\int_{S^2}F^{\rm em}/(2\pi)$, a down quark acquires the phase
$e^{-2\pi i m/3}$ around the Dirac string. At $m=1$, single-valuedness
requires the compensating color-center phase $e^{2\pi i/3}$ allowed by
the $\Z_3$ quotient~\cite{Tong:2017oea}. We use a color-singlet probe
with purely electromagnetic flux $m\in3\Z$. 
Its minimum positive flux is $6\pi/e$.\footnote{Reference~\cite{Eto:2020opf} constructed a dyon at the junction of two
electroweak $Z$ strings in a bosonic 2HDM by giving 
electric charge to a Nambu monopole. We leave for future work whether our charge relation
between the two Higgs vacua extends to this configuration once the
monopole core and the strings are included.} 
The hypercharge theta term is a total derivative and drops out
of perturbative scattering amplitudes around the trivial gauge background.
In $G_6$, the flux background on $S^2\times S^2$ in
Appendix~\ref{app:measure} has $\nu=1$, so its path-integral weight
contains the phase $e^{i\theta_Y}$. 
In flat spacetime, $\theta_Y$ enters the electric charge of an
external magnetic probe through the electromagnetic angle
$\theta_{\mathrm{em}}(z)$ in Eq.~\eqref{eq:em}. The Witten
effect~\cite{Witten:1979ey} gives the probe an electric charge:
\begin{align}
\frac{q}{e}=n-m\frac{\theta_{\mathrm{em}}(z)}{2\pi},\qquad n\in\Z .
\label{eq:dyon}
\end{align}
Attaching a color-singlet particle shifts $q$ by an integer multiple
of $e$. For $m\in 3\Z$, $q\bmod e$ is also independent of the $2\pi$
ambiguity in each $\beta_f$.

Charge conjugation reverses both $q$ and $m$, and parity reverses $m$
again, so ordinary CP requires a partner with charge $-q$ at the same
magnetic flux~\cite{Csaki:2010rv}. Such a partner would lie in the
vacuum $z'=Xz^*$ up to a hypercharge rotation. By Eq.~\eqref{eq:phases},
the phases $e^{i[\beta_f(z)+\beta_f(z')]}$ for $f=u,d,e$ are
$\xi_u^{-1}$, $\xi_d$, and $\xi_e$, respectively. With $\theta_3=0$
and $\Omega_3=1$, we also have $\xi_u=\xi_d$. For $m\in 3\Z$, the
integers $n,n'\in\Z$ for the two vacua in Eq.~\eqref{eq:dyon} drop out
because $e^{-2\pi i(n+n')}=1$. 
Equation~\eqref{eq:em} then gives
\begin{align}
\exp\!\left[-2\pi i\,\frac{q(z)+q(z')}{e}\right]
=e^{im[\theta_{\mathrm{em}}(z)+\theta_{\mathrm{em}}(z')]}=\Omega_Y^{\,m}.
\label{eq:pairing}
\end{align}
The relation extends to any $\theta_3$ with $\Omega_3=1$ (see
Eq.~\eqref{eq:pairingtheta3} in Appendix~\ref{app:vacuum-angles}).
It follows from the mass determinants in $z$ and $z'$ and does not use
the CP wall, so it holds in every flux sector. 
For $\Omega_3=1$, it gives an opposite charge in $z'$
exactly when $m\rho\in\Z$. For $\rho=p/N$, this is the condition
$N\mid m$ in Eq.~\eqref{eq:fluxconstraint}, under which a probe
crosses the wall in Eq.~\eqref{eq:wall} without leaving an excitation.
In the sectors that the wall annihilates, no charge in $z'$ is
opposite to $q$. Purely electromagnetic probes have $m\in3\Z$, so
their charge sums depend only on $\Omega_Y^3$. For $N=3$, every such
probe has an opposite-charge partner in $z'$ even though
$\Omega_Y\ne1$.

For $\Omega_3\ne1$, Eq.~\eqref{eq:pairingtheta3} contains an additional color factor. 
Color instantons then break CP, and $z$ and $z'$ are related only by
classical CP. The relation compares these two Higgs configurations at
scales $\Lambda_{\mathrm{QCD}}\ll\mu\ll m_W$, before matching to
hadronic degrees of freedom.

\section{Non-invertible CP in the Type-X model}
\label{sec:typex}

In the Standard Model with one Higgs doublet $H$, the phase in a CP
transformation $H\mapsto e^{i\chi}H^*$ can be removed by a hypercharge
gauge transformation. Suppose that the up-quark, down-quark, and
charged-lepton Yukawa matrices have rank three and are real in a common
weak basis. The quark mixing matrix is then orthogonal. Canonical CP
$H\mapsto H^*$ preserves all Yukawa interactions with $W_f=\mathbf1_3$
and $\xi_u=\xi_d=\xi_e=1$. At $(\theta_3,\theta_Y)=(0,\pi/4)$,
Eq.~\eqref{eq:invariants} for $G_6$ gives $\Omega_3=1$ and
$\Omega_Y=i$. The smallest $N$ allowed by
Eq.~\eqref{eq:quantumcpcondition} is $4$, so the CP wall annihilates
the unit-flux state. For real Yukawa matrices at $\theta_Y=\pi/4$,
canonical CP is thus non-invertible. The observed CKM phase excludes
this choice. Once the Yukawa interactions break CP, no wall coupled only
to hypercharge flux can undo the breaking.

In the 2HDM, each charged-fermion sector $f=u,d,e$ may couple to both
doublets, with Yukawa matrices $Y_1^f$ and $Y_2^f$. The doublet $H_a$
enters the down-quark and charged-lepton couplings directly, as in
$\bar Q_LY_a^dH_ad_R$, whereas the up-quark couplings use
$\widetilde H_a=i\sigma_2H_a^*$. 
We take all six matrices
$Y_a^f$ to be real in a single basis. 
For a scalar potential with
generic real coefficients, $H_a\mapsto H_a^*$ is the only CP
transformation of the doublets up to a hypercharge rotation~\cite{Ferreira:2009wh}. 
With $X=\mathbf1_2$ and $W_f=\mathbf1_3$, the determinant phases are
again unity. The same $N=4$ wall realizes canonical CP without a symmetry
that reverses the sign of one doublet.

In the Type-X model, quarks couple to $H_2$ and charged leptons to
$H_1$~\cite{Aoki:2009ha}. This assignment prevents tree-level
flavor-changing neutral Higgs exchange~\cite{Glashow:1976nt}. The
Yukawa interactions are 
\begin{equation}
-\mathcal L_Y=\bar Q_L(Y_2^dH_2d_R+Y_2^u\widetilde H_2u_R)+\bar L_LY_1^eH_1e_R+\hc 
\label{eq:yukawa}
\end{equation}
We take $Y_2^u$, $Y_2^d$, and $Y_1^e$ to be real with positive
determinants, and assume nondegenerate charged-fermion masses and
generic quark mixing angles. The relative Higgs phase enters the
renormalizable potential through the terms~\cite{Branco:2011iw}
\begin{align*}
V&\supset\left(-m_{12}^2+\lambda_6|H_1|^2+\lambda_7|H_2|^2
+\tfrac12\lambda_5 H_1^\dagger H_2\right)H_1^\dagger H_2
\\
&\quad+\hc ,
\end{align*}
with $|H_a|^2=H_a^\dagger H_a$. The generator $g$ of the classical
$\Z_2$ symmetry~\cite{Ferreira:2010ir} acts as
\begin{align*}
g:\quad (H_1,H_2)&\mapsto(-H_1,H_2),\\
e_{Ri}&\mapsto-e_{Ri},
\end{align*}
for $i=1,2,3$, with all other fields even. Since $H_1^\dagger H_2$ is
odd under $g$, invariance requires $m_{12}^2=\lambda_6=\lambda_7=0$.
We consider real $\lambda_5\ne 0$ and set the color, weak, and
gravitational theta angles to zero.

The up quarks couple only to $\widetilde H_2$, so $M_u(z)=z_2^*Y_2^u$
and $F_u(z)=(\det Y_2^u)z_2^3$ in our real Yukawa basis. Since
$\det Y_2^u\ne 0$, Eq.~\eqref{eq:phases} gives
\begin{align*}
(X_{21}z_1^*+X_{22}z_2^*)^3=\xi_u(z_2^*)^3
\end{align*}
for all $z_1,z_2$. Setting $z_2=0$ forces $X_{21}=0$, and unitarity
of $X$ then implies $X_{12}=0$, so $X$ is diagonal with entries
$X_{aa}=e^{i\alpha_a}$. Since both doublets carry hypercharge $1/2$,
a hypercharge gauge transformation can remove the phase $e^{i\alpha_2}$
from both doublets. CP then acts as $H_1\mapsto e^{i\chi}H_1^*$ and
$H_2\mapsto H_2^*$ with $\chi=\alpha_1-\alpha_2$. Under this
transformation, $H_1^\dagger H_2\mapsto e^{-i\chi}H_2^\dagger H_1$, so
invariance of the potential requires $ce^{-i\chi}=c^*$ for each
$c\in\{m_{12}^2,\lambda_6,\lambda_7\}$ and
$\lambda_5 e^{-2i\chi}=\lambda_5^*$. For real $\lambda_5\ne 0$, the
$\lambda_5$ condition restricts $\chi$ to $0$ or $\pi$ modulo $2\pi$.
Each parameter $c$ must then be real for $\chi=0$ or purely imaginary
for $\chi=\pi$, so both values preserve the potential when
$m_{12}^2=\lambda_6=\lambda_7=0$. 
The two possible CP transformations of the Higgs doublets are
\begin{align}
(H_1,H_2)(x)&\overset{\CP_c}{\longmapsto}(H_1^*,H_2^*)(x_P), \notag\\
(H_1,H_2)(x)&\overset{\CP_X}{\longmapsto}(-H_1^*,H_2^*)(x_P).
\label{eq:twoactions}
\end{align}
Canonical CP ($\CP_c$) acts on all fermions with $W_f=\mathbf1_3$. On
local fields,  $\CP_X=g\circ\CP_c$, and the minus signs of $e_R$ and
$H_1$ cancel in the lepton Yukawa interaction. Each $X$ satisfies
$XX^*=\mathbf1_2$, so both transformations belong to the CP1
class~\cite{Ferreira:2009wh}. The gauge-invariant bilinear
$\operatorname{Im}(H_1^\dagger H_2)$ tells them apart. It flips under
$\CP_c$ but not under $\CP_X$.

The classical theta terms do not change under $g$, and its quantum
phase comes from the measure of the three right-handed charged leptons.
Table~\ref{tab:indices} gives the one-generation index
$I_e=\nu+\widehat A$, and the Jacobian for three generations is
\begin{align}
J_g=(-1)^{3I_e}=(-1)^{\nu+\widehat A}=(-1)^\nu,
\label{eq:typexsignmeasure}
\end{align}
where $\widehat A$ is even on a closed spin four-manifold. For $\nu=1$, $J_g=-1$ and $g$ reverses the sign of the path integral. An ordinary quantum
realization of $g$ is then impossible. In terms of the theta angle,
this mixed $\Z_2$-$[U(1)_Y]^2$ anomaly is a shift of $\theta_Y$ by
$\pi$ modulo $2\pi$. We attach the wall of Eq.~\eqref{eq:wall} with
$p=1$ and $N=2$ to the interface for $g$. Since $(-1)^\nu$ does not
depend on $\theta_Y$, this wall cancels the anomaly at every
$\theta_Y$. 
By Eq.~\eqref{eq:flux}, the wall imposes $2n_{\hat{b}}+m=0$ with
$n_{\hat{b}}\in\Z$, so it annihilates states with odd magnetic flux
and has no inverse. On local Higgs operators, it still reverses the
sign of $H_1$. Because the operators multiplying $m_{12}^2$,
$\lambda_6$, and $\lambda_7$ are odd under $g$, radiative corrections
cannot generate these terms in this basis.

In the real Type-X Yukawa basis, canonical CP sends $F_f(z)$ to
$F_f(z)^*$ for each $f$, so Eq.~\eqref{eq:phases} gives
$\xi_u=\xi_d=\xi_e=1$. Under $\CP_X$, $F_u$ and $F_d$ still transform
by complex conjugation because both are proportional to $z_2^3$. 
For charged leptons, $F_e(z)=(\det Y_1^e)z_1^3$. Under $\CP_X$, $z_1$
goes to $-z_1^*$ and
\begin{align*}
F_e(-z_1^*,z_2^*)=(\det Y_1^e)(-z_1^*)^3=-F_e(z)^* ,
\end{align*}
so $\xi_e=-1$. Both transformations have $\xi_u=\xi_d=1$, and
Eq.~\eqref{eq:invariants} gives $\Omega_3=1$ at $\theta_3=0$ and
$\Omega_Y=e^{2i\theta_Y}\xi_e$ in $G_6$. Since $\Omega_Y=e^{2\pi i\rho}$
defines the hypercharge shift $2\pi\rho$ modulo $2\pi$, the two CP
transformations have
\begin{align*}
e^{2\pi i\rho_c}&=e^{2i\theta_Y},\\
e^{2\pi i\rho_X}&=-e^{2i\theta_Y}=e^{i(2\theta_Y+\pi)},
\end{align*}
and therefore
\begin{align}
\rho_c\equiv\frac{\theta_Y}{\pi},\qquad
\rho_X\equiv\frac{\theta_Y}{\pi}+\frac12\pmod 1 .
\label{eq:jumps}
\end{align}
The extra half period in $\rho_X$ comes from $\xi_e=-1$. By
Eq.~\eqref{eq:relativecp}, it is the anomaly of $g$. 
Ordinary $\CP_c$ and $\CP_X$ require
$\theta_Y\equiv 0$ and $\pi/2\pmod\pi$, respectively.

In the Type-X model, Eq.~\eqref{eq:jumps} shows that both shifts are
rational whenever $\theta_Y/\pi$ is rational. For a general 2HDM in
$G_6$, the Yukawa matrices enter through the phases
$\xi_f=F_f(Xz^*)/F_f(z)^*$ of Eq.~\eqref{eq:phases}, and
Eq.~\eqref{eq:invariants} gives
\begin{align*}
\rho\equiv\frac{\theta_Y}{\pi}
+\frac{1}{2\pi}\arg\!\left(\frac{\xi_d\xi_e}{\xi_u^2}\right)
\pmod 1 .
\end{align*}
Since the second term is independent of $\theta_Y$ for a given $X$
and fixed Yukawa matrices, the values of $\theta_Y$ that give a
rational shift form a set of measure zero.

For a rational shift $\rho\equiv p/N\pmod 1$, we take $N$ to be the
smallest positive integer for which $N\rho$ is an integer. By
Eq.~\eqref{eq:flux}, $m=N$ is the smallest positive flux that can
cross the wall in Eq.~\eqref{eq:wall} without leaving an excitation.
An arbitrarily small change in $\theta_Y$ can give an irrational shift
or a rational shift for which this minimum flux is as large as
desired~\cite{Choi:2022rfe}. Since the 2HDM leaves $\theta_Y$
undetermined, we choose $\theta_Y=\pi/4$, which gives $\rho_c=1/4$ and
$\rho_X=3/4$. Both walls then have $N=4$ and annihilate the $m=3$
probe state, which carries the smallest nonzero electromagnetic flux
$6\pi/e$ allowed without color flux.

By Eq.~\eqref{eq:phases}, no choice of $W_f$ restores ordinary CP at
$\theta_Y=\pi/4$. Adding a real soft-breaking term $m_{12}^2\ne 0$
explicitly breaks $g$ and $\CP_X$ but preserves the $\CP_c$ wall.
When $m_{12}^2=\lambda_5=\lambda_6=\lambda_7=0$, every $\chi$ is
allowed, and the three right-handed charged leptons give
$\Omega_Y=e^{i(2\theta_Y+3\chi)}$. At $\theta_3=0$ in $G_6$, the
choice $\chi=-2\theta_Y/3$ realizes ordinary CP at any $\theta_Y$. In
this limit, the CP transformation itself depends on $\theta_Y$.

Table~\ref{tab:yukawacp} shows how the Yukawa assignment determines
the quantum realization of $\CP_X$ in $G_6$ for real couplings with
$m_{12}^2=\lambda_6=\lambda_7=0$ and $\lambda_5\ne 0$. In all four
types of the 2HDM, the up quarks couple to $\widetilde H_2$, so $F_u\propto z_2^3$
excludes CP transformations that mix the two doublets. The $\lambda_5$
term then allows only $\chi=0$ and $\chi=\pi$, which give $\CP_c$ and
$\CP_X$ in Eq.~\eqref{eq:twoactions}, respectively. 
The $d_R$ and $e_R$ columns identify which doublet couples to each
sector. With $W_Q=W_L=\mathbf1_3$, a coupling to $H_1$ requires
$W_f=e^{-i\chi}\mathbf1_3$ and implies $\xi_f=1/\det W_f=e^{3i\chi}$,
which equals $-1$ for $\CP_X$. A coupling to $H_2$ instead gives
$W_f=\mathbf1_3$ and $\xi_f=1$. 
Since $\xi_u=1$ in all four types, Eq.~\eqref{eq:invariants} reduces to
\begin{align*}
\Omega_3=\frac{e^{2i\theta_3}}{\xi_d},\qquad
e^{2\pi i\rho_X}=\Omega_Y=e^{2i\theta_Y}\xi_d\xi_e .
\end{align*}
The $\theta_3$ column gives the angle for which $\Omega_3=1$.
With $\Omega_3=1$, ordinary $\CP_X$ needs $\rho_X\in\Z$, that is,
$\theta_Y\in\pi\Z$ for Types I and II. The extra $1/2$ in $\rho_X$ for
Types X and Y moves this condition to $\theta_Y\in\pi/2+\pi\Z$. Any
other rational $\rho_X$ gives a non-invertible $\CP_X$ wall.

The last two columns compare the four types at
$(\theta_3,\theta_Y)=(0,\pi/4)$, where canonical CP has $\rho_c=1/4$
in every type. Type I gives $\rho_X=\rho_c$ because all charged
fermions couple to $H_2$. Under $\CP_X$, Types II and Y reverse $d_R$,
$s_R$, and $b_R$. The resulting $\Omega_3=(-1)^3=-1$ means that a QCD
instanton breaks $\CP_X$ (see Sec.~\ref{sec:cpwall}). 
In Type X, the extra sign falls only on the right-handed charged leptons. They carry no
color, and $\CP_X$ has $\Omega_3=1$ and $\rho_X=3/4$. Type X is thus
the only type in which the two non-invertible CP transformations have
different hypercharge shifts at these angles.

\begin{table}[!htb]
\caption{CP in the four Yukawa types for $G_6$.
The $\theta_3$ column gives the color angle modulo $\pi$ at which
$\CP_X$ preserves the QCD instanton amplitude ($\Omega_3=1$).
In Types II and Y, this requires $\theta_3=\pi/2\bmod\pi$.
At $\theta_3=0$, a QCD instanton gives $\Omega_3=-1$ and breaks
$\CP_X$ in these two types. Canonical CP ($\CP_c$) has $\Omega_3=1$ at $\theta_3=0\bmod\pi$ and
$\rho_c=\theta_Y/\pi\bmod 1$ in every type. Ordinary $\CP_c$ therefore
requires $\theta_3,\theta_Y\in\pi\Z$. The fractions in the last two
columns are the hypercharge shifts of the non-invertible CP walls in
units of $2\pi$.}
\label{tab:yukawacp}
\centering
\setlength{\tabcolsep}{2pt}
\begin{tabular*}{\columnwidth}{@{\extracolsep{\fill}}lcccccc@{}}
\hline\hline
 & \multicolumn{2}{c}{Higgs doublet}
 & \multicolumn{2}{c}{$\CP_X$ ($\Omega_3=1$)}
 & \multicolumn{2}{c}{$(\theta_3,\theta_Y)=(0,\pi/4)$}\\
\cline{2-3}\cline{4-5}\cline{6-7}
Type & $d_R$ & $e_R$ & $\theta_3$ & $\rho_X$ & $\CP_c$ & $\CP_X$\\
\hline
I  & $H_2$ & $H_2$ & $0$     & $\rho_c$           & $1/4$ & $1/4$\\
II & $H_1$ & $H_1$ & $\pi/2$ & $\rho_c$           & $1/4$ & Broken by QCD\\
X  & $H_2$ & $H_1$ & $0$     & $\rho_c+\tfrac12$ & $1/4$ & $3/4$\\
Y  & $H_1$ & $H_2$ & $\pi/2$ & $\rho_c+\tfrac12$ & $1/4$ & Broken by QCD\\
\hline\hline
\end{tabular*}
\end{table}
For a general gauge group $G_k$, the Type-X lepton sign reversal
contributes $(-1)^{r^2\nu_r}$ with $r=6/k$, as follows from
Eq.~\eqref{eq:othergroups}. The two CP shifts differ by half a period when $r$ is odd, which occurs for $k=2,6$.

\subsection{CP properties of the two neutral Higgs vacua}
\label{sec:typexcharges}

For nonzero $v_1$ and $v_2$, the dependence of the potential on the
relative phase comes only from the $\lambda_5$ term:
\begin{align}
V(\delta)=\frac{\lambda_5v_1^2v_2^2}{4}\cos(2\delta)
              +\mathrm{constant},
\end{align}
where we use $\langle H_1^\dagger H_2\rangle=v_1v_2e^{i\delta}/2$. 
From Eq.~\eqref{eq:twoactions}, $\CP_c$ sends $\delta$ to
$-\delta$ and $\CP_X$ sends it to $\pi-\delta$ modulo $2\pi$.
For $\lambda_5>0$, each vacuum at $\delta=\pm\pi/2$ preserves the
generalized CP transformation $\CP_X$.
Table~\ref{tab:typexvacuumcp} shows which CP transformation preserves
each vacuum and which exchanges the two vacua for either sign of
$\lambda_5$.

\begin{table}[ht]
\caption{The sign of $\lambda_5$ determines which CP
transformation preserves each of the two neutral Type-X vacua and
which exchanges them. We take real $\lambda_5\ne0$, $v_1v_2>0$, and $m_{12}^2=\lambda_6=\lambda_7=0$. The relative Higgs phase
$\delta$ is given modulo $2\pi$. In $G_6$, both CP transformations
are exact non-invertible symmetries at
$(\theta_3,\theta_Y)=(0,\pi/4)$.}
\label{tab:typexvacuumcp}
\centering
\setlength{\tabcolsep}{2pt}
\renewcommand{\arraystretch}{1.12}
\begin{tabular*}{\columnwidth}{@{\extracolsep{\fill}}lccc@{}}
\hline\hline
Coupling & \shortstack{Phases $\delta$\\at the minima} &
\shortstack{CP preserving\\each vacuum} &
\shortstack{CP exchanging\\the two vacua}\\
\hline
$\lambda_5<0$ & $0,\ \pi$         & $\CP_c$ & $\CP_X$\\
$\lambda_5>0$ & $+\pi/2,\ -\pi/2$ & $\CP_X$ & $\CP_c$\\
\hline\hline
\end{tabular*}
\end{table}

We set the charged Higgs components to zero and minimize $V(\delta)$
at fixed $v_1$ and $v_2$. 
To
verify stability against charged and radial Higgs fluctuations, we take
$v_a,\lambda_a,\kappa>0$ in the potential
\begin{align}
V={}&\frac12\sum_{a=1}^2\lambda_a
 \big(H_a^\dagger H_a-v_a^2/2\big)^2
 +\kappa\,|H_1^T i\sigma_2H_2|^2
 \notag\\
 &+|\lambda_5|\,|H_1^\dagger H_2|^2
 +\lambda_5\,\operatorname{Re}\big[(H_1^\dagger H_2)^2\big].
\label{eq:vacuum}
\end{align}
The first line vanishes when $H_a^\dagger H_a=v_a^2/2$ and
$H_1^T i\sigma_2H_2=0$. In a gauge with $H_1=(0,v_1)^T/\sqrt2$,
the latter condition forces the charged component of $H_2$ to vanish.
For $\lambda_5>0$, the second line equals
$2|\lambda_5|[\operatorname{Re}(H_1^\dagger H_2)]^2$.
For $\lambda_5<0$, it equals
$2|\lambda_5|[\operatorname{Im}(H_1^\dagger H_2)]^2$. 
For either sign of $\lambda_5$, the full potential has its global
minimum $V=0$ at both phases listed in Table~\ref{tab:typexvacuumcp}. 
The two vacua are gauge-inequivalent because $H_1^\dagger H_2$ takes
opposite signs in the two minima.

With $v^2=v_1^2+v_2^2$, the kinetic term for the relative phase
$\delta$ is $\tfrac12(v_1v_2/v)^2(\partial_\mu\delta)^2$. In
Eq.~\eqref{eq:vacuum}, the squared masses of this neutral mode and the
charged Higgs boson are $|\lambda_5|v^2$ and $\kappa v^2/2$,
respectively.

To describe the radial modes $h_a$, we write
$H_a^0=e^{i\phi_a}(v_a+h_a)/\sqrt{2}$ at fixed vacuum phases. At either minimum, $|\lambda_5|+\lambda_5\cos(2\delta)=0$ and the
$\kappa$ term vanishes for neutral fields. The radial mass matrix is then given by $\operatorname{diag}(\lambda_1v_1^2,\lambda_2v_2^2)$. Since the Type-X Yukawa
interaction in Eq.~\eqref{eq:yukawa} couples the $\tau$ lepton only to
$H_1$, the mass eigenstate $h_2$ has no tree-level coupling to
$\tau^+\tau^-$. Radial mixing vanishes here because of the specific
quartic couplings in Eq.~\eqref{eq:vacuum}. Changing the coefficients
of $|H_1|^2|H_2|^2$ and $|H_1^\dagger H_2|^2$ induces mixing between
$h_1$ and $h_2$ without breaking $g$ or either CP symmetry of the
potential. 
The combination $h=(v_1 h_1+v_2 h_2)/v$ is the
fluctuation along the vacuum direction, and the quartic couplings can
be chosen so that $h$ is the 125~GeV mass eigenstate. In this
alignment limit, $h$ has Standard Model tree-level couplings to $W$
and $Z$, and its $h_1$ component reproduces the Standard Model
coupling $(v_1/v)(m_\tau/v_1)=m_\tau/v$ to $\tau^+\tau^-$.

This alignment can occur with additional Higgs bosons at the
electroweak scale~\cite{Gunion:2002zf}. Since the exact $\Z_2$ symmetry forbids the
soft-breaking term $m_{12}^2$ and both vacuum expectation values are
nonzero, the two stationarity conditions fix the coefficients of
$|H_1|^2$ and $|H_2|^2$. There is then no independent mass parameter
that can raise the extra Higgs masses far above $v$ at fixed
perturbative quartic couplings~\cite{Gunion:2002zf,Branco:2011iw}.

For the potential in Eq.~\eqref{eq:vacuum} with $m_{12}^2=0$ and
$\lambda_5>0$, we denote the two degenerate vacua at $\delta=\pm\pi/2$
by $z_\pm$. 
At $\theta_Y=\pi/4$, the exact $\CP_X$ preserves each vacuum and
the exact $\CP_c$ exchanges them. The sign reversal $g$ also
exchanges $z_+$ and $z_-$.
The gauge-invariant order parameter $\operatorname{Im}(H_1^\dagger H_2)$
is odd under $g$ and has tree-level expectation values $\pm v_1v_2/2$. 
Each vacuum spontaneously breaks the quantum symmetry generated on
local fields by $g$.\footnote{If different regions
settle into the two Higgs vacua after inflation, domain walls with
finite tension can form between them~\cite{Battye:2011jj}. 
A purely imaginary soft mass $m_{12}^2=i\mu^2$ with real
$\mu^2$ adds $2\mu^2\operatorname{Im}(H_1^\dagger H_2)$ to the
potential. This term explicitly breaks $g$ and $\CP_c$. It lowers
the energy of one vacuum relative to the other and allows the
domain walls to decay. The favored vacuum preserves the
non-invertible $\CP_X$ with $\rho_X=3/4$ and hence has a vanishing
electron EDM. At fixed $v_1$ and $v_2$, a sufficiently large soft
mass also allows the extra scalars to decouple. We leave the
cosmological evolution of the domain walls for future work.}

\subsection{Electric charge of a magnetic probe in the two Higgs vacua}
\label{sec:typexprobe}

For an external magnetic probe with magnetic charge $m$, let $q_\pm$
denote its electric charge in the vacuum $z_\pm$. In Eq.~\eqref{eq:yukawa}, the three
Yukawa matrices have positive determinants, and the $3\times 3$ mass
matrices $M_u$, $M_d$, and $M_e$ are proportional to $z_2^*$, $z_2$,
and $z_1$, respectively. The determinant phases are therefore
$\beta_u=-3\phi_2$, $\beta_d=3\phi_2$, and $\beta_e=3\phi_1$ modulo
$2\pi$.\footnote{Let $\bar\theta_3=\theta_3-\beta_u-\beta_d$ denote the strong CP phase
in a given vacuum. Since $\CP_X$ preserves each vacuum and
$\Omega_3=1$, Eq.~\eqref{eq:strongpair} in Appendix~\ref{app:vacuum-angles} gives 
$\bar\theta_3\equiv-\bar\theta_3\pmod{2\pi}$. Hence, $\bar\theta_3=0$
or $\pi$ modulo $2\pi$.} 
Substituting these phases into
Eq.~\eqref{eq:em} gives
\begin{align}
\theta_{\mathrm{em}}(z)=\theta_Y-3\delta .
\label{eq:typexem}
\end{align}

For the minimum electromagnetic flux $m=3$, Eq.~\eqref{eq:dyon} gives
$q_\pm/e\equiv -3\theta_Y/(2\pi)\pm 9/4\pmod 1$ at $\delta=\pm\pi/2$,
which reduces to
\begin{align}
\frac{q_\pm}{e}\equiv-\frac{3\theta_Y}{2\pi}\pm\frac14\pmod 1 .
\label{eq:twocharges}
\end{align}
Table~\ref{tab:vacua} identifies the vacuum reached by each CP
transformation and gives the charge of the same probe in each vacuum.
At $\theta_Y=\pi/4$, the charges are $-e/8$ and $3e/8$ modulo $e$. 
Their opposites, $e/8$ and $-3e/8$, do not occur in either vacuum, so
ordinary CP is excluded. 
At $\theta_Y=\pi/2$, the two charges are $e/2$
and $0$. Each equals its opposite modulo $e$, as ordinary $\CP_X$
requires.

\begin{table}[!htb]
\caption{For $\lambda_5>0$, canonical CP ($\CP_c$) exchanges the two
Type-X vacua, and $\CP_X$ preserves each vacuum. The table gives the
electric charge $q$, modulo $e$, of an external magnetic probe with
$m=3$ placed in each vacuum, for $\theta_3=0$ in $G_6$. At
$\theta_Y=\pi/4$, the opposite charges $e/8$ and $-3e/8$ do not occur
in either vacuum for $m=3$. At $\theta_Y=\pi/2$, each charge equals
its own negative modulo $e$.}
\label{tab:vacua}
\centering
\setlength{\tabcolsep}{2pt}
\renewcommand{\arraystretch}{1.12}
\begin{tabular*}{\columnwidth}{@{\extracolsep{\fill}}lcc@{}}
\hline\hline
Initial vacuum & $z_+\ (\delta=+\pi/2)$ & $z_-\ (\delta=-\pi/2)$\\
\hline
Vacuum after $\CP_c$ & $z_-$ & $z_+$\\
Vacuum after $\CP_X$ & $z_+$ & $z_-$\\
\hline
$q/e$ at $\theta_Y=\pi/4$ & $-1/8$ & $3/8$\\
$q/e$ at $\theta_Y=\pi/2$ & $1/2$ & $0$\\
\hline\hline
\end{tabular*}
\end{table}

Equation~\eqref{eq:pairing} determines, modulo $e$, the sum of the
electric charges of a magnetic probe in a vacuum and in its CP image. 
For $\CP_X$, which maps each vacuum to itself, the charge sum in
Eq.~\eqref{eq:pairing} is $2q_\pm$. The exchange of $z_+$ and $z_-$
under $\CP_c$ turns it into $q_++q_-$ (see Table~\ref{tab:vacua}).
Equation~\eqref{eq:pairing} then reads
\begin{align*}
2q_+/e&\equiv 2q_-/e\equiv-m\rho_X\pmod1 &&(\CP_X),\\
(q_++q_-)/e&\equiv-m\rho_c\pmod1 &&(\CP_c).
\end{align*}
For $m=3$ at $\theta_Y=\pi/4$, the right-hand sides are $3/4$ and $1/4$
modulo one. The charges in Eq.~\eqref{eq:twocharges} satisfy both
relations. The difference of the two relations for $q_+$ is
\begin{align}
\frac{q_+-q_-}{e}\equiv-m(\rho_X-\rho_c)\equiv-\frac{m}{2}\pmod1 .
\label{eq:chargedifference}
\end{align}
The hypercharge anomaly of the $\Z_2$ transformation $g$ fixes this
difference without Eq.~\eqref{eq:pairing}. If $z_2$ is real and
positive in both vacua, $g$ sends one vacuum to the other by
$z_1\to-z_1$. The quark mass matrices stay unchanged, and $M_e$ becomes
$-M_e$. For three generations, $\det(-M_e)=-\det M_e$, and $\beta_e$
shifts by $\pi$ modulo $2\pi$. The difference of the two
electromagnetic angles in Eq.~\eqref{eq:em} is then $\pi$ modulo
$2\pi$, because the quark phases and $\theta_Y$ drop out. For
$m\in3\Z$, the Witten effect in Eq.~\eqref{eq:dyon} yields
\begin{align}
e^{-2\pi i(q_+-q_-)/e}=(-1)^m .
\end{align}
At $m=3$, the two charges differ by $e/2$ modulo $e$. The result holds
also for irrational $\theta_Y/\pi$, where $\CP_c$ and $\CP_X$ have no
finite hypercharge wall. 
This derivation compares the charge of the
probe in the two vacua without passing it through the wall for $g$,
which annihilates the $m=3$ flux state.

For other Yukawa assignments, the $m=3$ charges also differ
by $e/2$ modulo $e$ if $F_u$ and $F_d$ acquire the same phase under
$g$ and the hypercharge contribution to the fermion measure is
$(-1)^\nu$ in $G_6$. This result holds at any $\theta_3$ because the
gauge theta angles contribute equally to the two electromagnetic angles
and cancel in their difference. In Type I, all charged fermions couple
to $H_2$. Reversing the sign of $H_1$ leaves all three mass determinants
unchanged, so the probe has the same charge modulo $e$ in both vacua.
Equation~\eqref{eq:unitchargedifference} in Appendix~\ref{app:measure}
gives the charge difference for arbitrary phases acquired by the
determinants under $g$.

\subsection{Magnetic flux sectors and dynamical monopoles}
\label{sec:monopoles}

\begin{figure}[!htb]
\centering
\setlength{\unitlength}{1pt}\footnotesize
\begin{picture}(231,58)
\put(106,3){\linethickness{1.2pt}\line(0,1){40}}
\put(106,51){\makebox(0,0){CP wall}}
\put(0,32){\makebox(36,0)[r]{$m=3$}}
\put(43,32){\vector(1,0){56}}
\put(106,32){\makebox(0,0){\boldmath$\times$}}
\put(122,32){\makebox(0,0)[l]{state annihilated}}
\put(0,12){\makebox(36,0)[r]{$m=12$}}
\put(43,12){\vector(1,0){98}}
\put(148,12){\makebox(0,0)[l]{flux transmitted}}
\end{picture}
\caption{The vertical line represents either the $\CP_c$ or
the $\CP_X$ wall of Eq.~\eqref{eq:wall} in the Type-X model at
$(\theta_3,\theta_Y)=(0,\pi/4)$. In $G_6$, an external probe carrying
only electromagnetic flux $\Phi_{\rm em}$ has
$m=e\Phi_{\rm em}/(2\pi)\in3\Z$. The probe crosses the wall without
leaving an excitation if and only if $m$ is a multiple of four.
Each wall annihilates the $m=3$ state, and the smallest positive
electromagnetic flux it transmits has $m=12$.}
\label{fig:cpflux}
\end{figure}
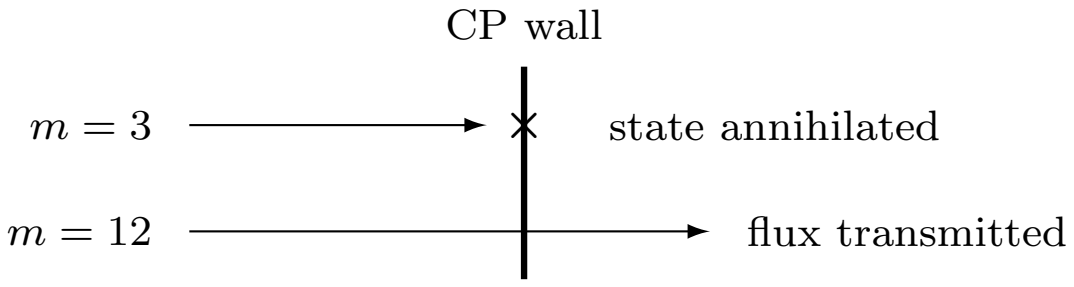

The charge spectrum in Table~\ref{tab:vacua} excludes ordinary
CP at $\theta_Y=\pi/4$. To see why the two CP walls at this angle have
no inverse, we can follow a state of definite magnetic flux across
either wall, as in Fig.~\ref{fig:cpflux}.

In the Type-X model in $G_6$ at $\theta_3=0$, a probe carrying only
electromagnetic flux has $m\in 3\Z$. 
For the walls in Eq.~\eqref{eq:wall}, Eq.~\eqref{eq:flux} implies that the
probe can cross without leaving an excitation on the wall if and only
if $N$ divides $m$. At $\theta_Y=\pi/4$, both CP walls have $N=4$, so
each annihilates the $m=3$ state and has no inverse. The transmitted
electromagnetic fluxes satisfy $m\in 3\Z\cap 4\Z=12\Z$, so the
smallest positive flux that can cross has $m=12$.

We can still compare the $m=3$ charges in Table~\ref{tab:vacua} by
placing the probe in each vacuum. At general $\theta_3$, the
electromagnetic angle in Eq.~\eqref{eq:emtheta3} contains the term
$2\theta_3/3$. This term takes the same value in $z_+$ and $z_-$ and
cancels in their difference. By Eqs.~\eqref{eq:dyon}
and~\eqref{eq:unitchargedifference}, $q_+-q_-$ stays at
$e/2$ modulo $e$ for any $\theta_3$, as in
Eq.~\eqref{eq:chargedifference}. 
At $\theta_3=0$, ordinary CP requires
$\theta_Y\in(\pi/2)\Z$, for which both charges lie in $(e/4)\Z$. If
either $q_+$ or $q_-$ lies outside $(e/4)\Z$, ordinary CP is ruled out
in this model. 
A finite CP wall, however, also requires $\rho$ in the hypercharge
shift $2\pi\rho$ to be rational. 
Since the charges in Eq.~\eqref{eq:twocharges} depend continuously on
$\theta_Y$, irrational values of $\rho$ can give charges arbitrarily
close to those at $\theta_Y=\pi/4$.

For the transmitted probe with $m=12$, 
Eqs.~\eqref{eq:dyon} and~\eqref{eq:typexem}
give
\begin{align}
    \frac{q_+}{e}\equiv \frac{q_-}{e}\equiv-\frac{6\theta_Y}{\pi}\pmod1.
\end{align} 
At $\theta_Y=\pi/4$, this probe has charge $e/2$ modulo $e$
in both vacua. Since $-e/2\equiv e/2\pmod e$, this charge satisfies
the opposite-charge condition for ordinary CP. At the angles where
ordinary CP exists in this model, $\theta_Y\in(\pi/2)\Z$, the same
probe has charge zero modulo $e$ in both vacua. 
Changing $\theta_Y$ from $\pi/3$ to $\pi$ shifts the electric charge
of a probe with flux $m$ by $-me/3$ in each vacuum. For a probe
carrying only electromagnetic flux, $m$ is a multiple of three.
Its charge modulo $e$ is thus the same at both angles, although
canonical CP is non-invertible at $\theta_Y=\pi/3$ and ordinary
at $\theta_Y=\pi$. 

We can distinguish walls that implement the same CP transformation. 
On the Higgs and fermion fields, applying $\CP_c$ followed
by the sign reversal $g$ gives $\CP_X$. At $\theta_Y=\pi/6$, the two
implementations also give the same shift of the hypercharge angle.
Table~\ref{tab:typexwallflux} compares their effects on a magnetic
probe.

\begin{table}[!htb]
\caption{Magnetic flux transmitted by the walls of
Eq.~\eqref{eq:wall} in the Type-X model at
$(\theta_3,\theta_Y)=(0,\pi/6)$ in $G_6$.
The hypercharge shift is given in units of $2\pi$.
A flux $m$ is transmitted if the probe crosses without leaving a
wall excitation. The transformation $g$ reverses the signs of $H_1$
and the three right-handed charged leptons. The last row gives the
total shift and the transmitted fluxes when the probe encounters
the $\CP_c$ wall before the $g$ wall.}
\label{tab:typexwallflux}
\centering
\setlength{\tabcolsep}{2pt}
\renewcommand{\arraystretch}{1.12}
\begin{tabular*}{\columnwidth}{@{\extracolsep{\fill}}lccc@{}}
\hline\hline
Wall configuration & Shift & Transmitted $m$ & $m=3$ state\\
\hline
$\CP_X$ wall & $2/3$ & $3\Z$ & Transmitted\\
$\CP_c$ wall & $1/6$ & $6\Z$ & Annihilated\\
$g$ wall     & $1/2$ & $2\Z$ & Annihilated\\
\hline
\shortstack[l]{$\CP_c$ wall followed\\by the $g$ wall}
 & $\tfrac16+\tfrac12=\tfrac23$ & $6\Z$
 & \shortstack{Annihilated\\ by $\CP_c$ wall}\\
\hline\hline
\end{tabular*}
\end{table}
By Eq.~\eqref{eq:flux}, the $\CP_X$ wall transmits an
$m=3$ probe. To cross the $\CP_c$ wall and then the $g$ wall, the
flux must belong to $6\Z\cap2\Z=6\Z$. The $\CP_c$ wall thus
annihilates the $m=3$ state before the probe reaches the $g$ wall.

In a vacuum that preserves $\CP_X$, ordinary and non-invertible
$\CP_X$ impose the same constraints on local operators
(Sec.~\ref{sec:operators}). Without dynamical monopoles, the distinction
appears in the electric charge induced by magnetic flux imposed through a
sphere around an external line. If an ultraviolet (UV) completion contains monopoles, a dynamical
monopole can screen a line with the same gauge charges. The generator
of the magnetic $\Z_N$ one-form symmetry acts on a line of flux $m$ by
$e^{2\pi i m/N}$, so every dynamical monopole must have $m\in N\Z$
for this subgroup to remain exact~\cite{Gaiotto:2014kfa}. The breaking
of a magnetic one-form symmetry by monopoles can also break a
non-invertible symmetry constructed from it, as shown for chiral
symmetries in Ref.~\cite{Cordova:2022ieu}.

At $\theta_Y=\pi/4$, a dynamical $m=3$ monopole would break the
magnetic $\Z_4$ symmetry used by both CP walls. An $m=12$ monopole satisfies
the magnetic charge condition. 
Our prediction of $e/2$ modulo $e$ applies to an external probe. 
For a dynamical $m=12$ monopole, we would need to match the monopole to this
probe and check that CP preserves the monopole spectrum and
interactions. We leave both steps for future work.

\subsection{CP-odd operators and the electron EDM}
\label{sec:operators}

In flat spacetime, we normalize a spherical CP wall to $1$ when it
encloses no operator and carries no magnetic flux. Moving the wall past
a local Higgs or dipole operator replaces the operator by its classical
CP image. 
In the enclosed region $\mathcal V$, the hypercharge theta term flips
sign. This term is proportional to $\int\dd^4x\,B_{\mu\nu}\widetilde
B^{\mu\nu}$, where $B_{\mu\nu}$ is the hypercharge field strength and
$\widetilde B^{\mu\nu}=\epsilon^{\mu\nu\rho\sigma}B_{\rho\sigma}/2$.
Since $B_{\mu\nu}\widetilde B^{\mu\nu}$ is a total derivative, this
change reduces to a Chern-Simons term on $\partial\mathcal V$, and the
wall cancels it. 
A CP-odd Higgs or dipole
term $c_{\mathrm{odd}}\mathcal O_-$ shifts the action by
$-2c_{\mathrm{odd}}\int_{\mathcal V}\dd^4x\,\mathcal O_-$. Because
$\mathcal O_-$ is not a total derivative, this shift depends on the
fields throughout $\mathcal V$, and no term on the wall can cancel it.
The wall is therefore topological, and CP is a symmetry, only if
$c_{\mathrm{odd}}=0$.

Gauge invariance and the sign reversal $g$ allow the dimension-six
scalar interaction:
\begin{align}
\Delta V=\frac{C_6}{\Lambda^2}
  (H_1^\dagger H_1)(H_1^\dagger H_2)^2+\hc ,
\label{eq:scalar}
\end{align}
where $\Lambda$ is the scale of new physics. 
Both CP transformations map $(H_1^\dagger H_2)^2$ to its Hermitian
conjugate because squaring removes the extra minus sign in $\CP_X$.
For real $\lambda_5$, $C_6$ must be real, and the Hermitian operator
$i(H_1^\dagger H_1)[(H_1^\dagger H_2)^2-(H_2^\dagger H_1)^2]$ is
forbidden. In the Type-X Yukawa basis, $C_6$ and $\lambda_5$ acquire
the same phase under a relative rephasing of the Higgs doublets.
The condition $\operatorname{Im}(C_6\lambda_5^*)=0$ is invariant
under this rephasing. 
Both CP symmetries also forbid the operators
$(H_a^\dagger H_a)B_{\mu\nu}\widetilde B^{\mu\nu}$. 
After electroweak symmetry breaking, these operators would induce
CP-odd neutral Higgs couplings to $\gamma\gamma$, $Z\gamma$, and $ZZ$.

The dimension-six electron hypercharge dipole operator in the
charged-lepton mass basis is~\cite{Dermisek:2024ohe}
\begin{align}
\Delta\mathcal L=\frac{C_{eB}^{ee}}{\Lambda^2}
  (\bar L_{Le}\sigma^{\mu\nu}e_R)H_1 B_{\mu\nu}+\hc ,
\label{eq:dipole}
\end{align}
where $L_{Le}=(\nu_{eL},e_L)^T$ and
$\sigma^{\mu\nu}=i[\gamma^\mu,\gamma^\nu]/2$. 
Under $\CP_X$, the minus signs on $H_1$ and $e_R$ cancel, so either
CP symmetry maps this operator to its Hermitian conjugate and requires
$C_{eB}^{ee}y_e^*$ to be real, i.e., $\operatorname{Im}(C_{eB}^{ee}y_e^*)=0$,
where $y_e$ is the electron Yukawa coupling. Since the dipole
operator is even under $g$, this reality condition comes from CP. 
We define the electron EDM by
$\mathcal L_{\mathrm{EDM}}=-id_e\bar e\sigma^{\mu\nu}\gamma_5e
F^{\mathrm{em}}_{\mu\nu}/2$. After the electron mass is made real and
positive, the photon component of $B_{\mu\nu}$ in
Eq.~\eqref{eq:dipole} gives
\begin{align}
d_e^{(B)}=-\frac{\sqrt{2}\,v_1\cos\theta_W}{\Lambda^2}\,
          \frac{\operatorname{Im}(C_{eB}^{ee}y_e^*)}{|y_e|} .
\label{eq:edmmatching}
\end{align}
For $\lambda_5>0$, a hypercharge gauge transformation makes
$\langle H_2^0\rangle$ real, and $\langle H_1^0\rangle$ is then purely
imaginary. Both vacuum expectation values become real in the basis
$(iH_1,H_2)$, where $\CP_X$ acts as complex conjugation.
At $\theta_Y=\pi/4$, $\CP_X$ forbids mixing between
CP-even and CP-odd neutral Higgs fields, and the electron EDM vanishes
to all orders in each vacuum. Ordinary $\CP_X$ at $\theta_Y=\pi/2$
imposes the same local operator constraints and also gives $d_e=0$.
For $\lambda_5<0$, $\CP_c$ instead gives $d_e=0$ at
$\theta_Y=\pi/4$ (Table~\ref{tab:typexvacuumcp}).

In flat spacetime, the hypercharge theta term is a total derivative
and gives no vertex in perturbation theory around the trivial gauge
background. With the other couplings fixed, the electron EDM thus
vanishes order by order even when $\theta_Y/\pi$ is irrational. At
$\theta_Y=\pi/4$, however, the Higgs vacuum preserves an exact
non-invertible CP symmetry. If this non-invertible CP symmetry remains exact in the UV completion,
heavy-particle threshold corrections and nonperturbative effects from
monopoles or dyons cannot generate an electron EDM or CP-odd Higgs
couplings. As explained in Sec.~\ref{sec:monopoles}, preserving
the magnetic $\Z_4$ one-form symmetry used to construct the wall
requires the magnetic flux $m$ of every dynamical monopole or dyon to
be a multiple of four, and the spectrum and interactions of these
states must also respect CP.

\section{A CKM phase from the Higgs vacuum}
\label{sec:ckmphase}

In the Type-X model, all quarks couple to $H_2$. Its vacuum
phase cancels in both $M_uM_u^\dagger$ and $M_dM_d^\dagger$.
For real Yukawa couplings, the CKM matrix
can then be chosen real. To obtain a CKM phase, we couple the first two
left-handed quark doublets to $H_1$ and the third to $H_2$ in both
quark sectors~\cite{Branco:1996bq,Nebot:2018nqn,Ferro-Hernandez:2024snl}.
Charged leptons couple to $H_1$. 
This assignment shows how spontaneous CP breaking in the Higgs sector
can produce a physical CKM phase. 
With the right-handed quarks fixed, the sign
reversal in $\CP_X$ acts on $Q_{L1}$ and $Q_{L2}$ as well as on
$H_1$ and $e_R$ to preserve the quark Yukawa interactions. A real and nonzero $m_{12}^2$ explicitly
breaks $\CP_X$ and preserves $\CP_c$ in the scalar potential.

For $\lambda_5>0$, the sum of the potential in Eq.~\eqref{eq:vacuum} and the soft term is minimized when
$\operatorname{Re}(H_1^\dagger H_2)=m_{12}^2/(2\lambda_5)$.
Since $\operatorname{Re}\langle H_1^\dagger H_2\rangle
=v_1v_2\cos\delta/2$, the two neutral minima have phases $\pm\delta$
with
\begin{align}
\cos\delta=\frac{m_{12}^2}{\lambda_5v_1v_2},
\qquad 0<|m_{12}^2|<\lambda_5v_1v_2 .
\label{eq:softphase}
\end{align}
Choosing $\phi_1=0$ makes the first two rows of each quark
mass matrix real. The third row of $M_u$ carries $e^{-i\delta}$ from
$\widetilde H_2$, and the third row of $M_d$ carries $e^{i\delta}$
from $H_2$. Removing these phases leaves real matrices with orthogonal
left-handed rotations $O_u$ and $O_d$. Then, the CKM matrix is determined by
\begin{align}
V_{\rm CKM}(\delta)=O_u^T\operatorname{diag}(1,1,e^{2i\delta})O_d,
\label{eq:ckm}
\end{align}
which satisfies $V_{\rm CKM}(-\delta)=V_{\rm CKM}(\delta)^*$. 
For the real quark rotations $O_u$ and $O_d$ given in Ref.~\cite{Nebot:2018nqn}, the Higgs vacuum phase
$\delta=\pi/8$ gives realistic CKM mixing, with $|V_{cb}|=0.041$
and a Jarlskog invariant of magnitude
$|J|\simeq3.2\times10^{-5}$. 
Changing the vacuum phase from $\delta$ to $-\delta$ leaves the
magnitude of each CKM element unchanged and reverses the sign of $J$.\footnote{For this Yukawa assignment, a nonzero $J$ requires
tree-level flavor-changing neutral Higgs couplings in both quark
sectors. For more details, see Ref.~\cite{Nebot:2018nqn}.}

In the gauge $\phi_1=0$, the charged-lepton
mass matrix $M_e$ is also real, and we take $\det M_e>0$.
For $M_u$, we assume that the real matrix obtained by factoring
$e^{-i\delta}$ out of its third row has a positive determinant.
We make the same assumption for $M_d$ after factoring
$e^{i\delta}$ out of its third row.
Hence, the mass determinant phases in the vacuum at $\delta$ are $(\beta_u,\beta_d,\beta_e)=(-\delta,\delta,0)$ modulo $2\pi$. The
quark phases cancel in the strong CP phase $\bar\theta_3=\theta_3-\beta_u-\beta_d$, so
$\theta_3=0$ gives $\bar\theta_3=0$ at tree level in both vacua even
though their Jarlskog invariants are
nonzero~\cite{Ferro-Hernandez:2024snl}.

In the electromagnetic angle, however, the up- and down-quark phases
do not cancel because up and down quarks have different electric
charges. For the vacuum at $\delta$, Eq.~\eqref{eq:em} gives the tree-level result
$\theta_{\mathrm{em}}=\theta_Y+\tfrac43(-\delta)+\tfrac13\delta=\theta_Y-\delta$.
Canonical CP takes $\delta$ to $-\delta$ and $J$ to $-J$, so the
electromagnetic angle in the other vacuum is $\theta_Y+\delta$. Let
$q(J)$ and $q(-J)$ be the electric charges of the same probe with
flux $m$ in these two vacua. Equation~\eqref{eq:dyon} then gives
\begin{align}
\frac{q(J)}{e}  &\equiv -\frac{m}{2\pi}(\theta_Y-\delta) \pmod 1,\\
\frac{q(-J)}{e} &\equiv -\frac{m}{2\pi}(\theta_Y+\delta) \pmod 1 .
\end{align}
For $m=3$, the $\delta$-dependent terms cancel in the sum of the two
charges, and we obtain
\begin{align}
\frac{q(J)+q(-J)}{e}\equiv-\frac{3\theta_Y}{\pi}\pmod 1,
\end{align}
in agreement with Eq.~\eqref{eq:pairing} since $\xi_u=\xi_d=\xi_e=1$
for $\CP_c$. Ordinary $\CP_c$ would reverse the electric charge at
fixed magnetic flux and require this sum to vanish modulo $e$. At
$(\theta_3,\theta_Y)=(0,\pi/4)$, however, the sum is $e/4$ modulo $e$,
so ordinary $\CP_c$ is excluded. Because $\Omega_3=1$ and $\Omega_Y=i$
satisfy Eq.~\eqref{eq:quantumcpcondition} with smallest integer $N=4$
at these angles, the corresponding wall realizes an exact
non-invertible $\CP_c$ symmetry that exchanges the vacua with Jarlskog
invariants $J$ and $-J$.

We argue that the $m=3$ probe charges still sum to $e/4$ modulo $e$
below the QCD confinement scale at $(\theta_3,\theta_Y)=(0,\pi/4)$.
The exact $\CP_c$ symmetry exchanges the two vacua and maps
each quark mass matrix to its complex conjugate. One-loop corrections to the quark masses can generate a nonzero
$\bar\theta_3$~\cite{Ferro-Hernandez:2024snl}. 
Since $\Omega_3=1$,
Eq.~\eqref{eq:strongpair} requires
$\bar\theta_3(-J)\equiv-\bar\theta_3(J)\pmod{2\pi}$. 
Canonical $\CP_c$ also maps the quark condensate in one vacuum to the quark
condensate in the other. The resulting shifts
of $\theta_{\rm em}$ have opposite signs and cancel in
$q(J)+q(-J)$ modulo $e$.

Choosing either vacuum spontaneously breaks $\CP_c$, so EDM
measurements constrain CP violation in that vacuum. In the absence
of cancellations, the neutron EDM bound requires
$|\bar\theta_3|\lesssim10^{-10}$~\cite{Abel:2020pzs,ParticleDataGroup:2024cfk}.
Two-loop Barr-Zee diagrams~\cite{Barr:1990vd} can also generate an electron EDM.
If CP-odd electron-nucleon interactions are negligible, the
$\mathrm{HfF}^+$ measurement gives
$|d_e|<4.1\times10^{-30}\,e\,\mathrm{cm}$ at the 90\% confidence level~\cite{Roussy:2022cmp,ParticleDataGroup:2024cfk}. A calculation of $\bar\theta_3$ and $d_e$ for the scalar potential
and Yukawa parameters is left for future work.

\section{Conclusion and discussion}
\label{sec:conclusion}

In this paper, we classified generalized CP symmetries in the 2HDM for
the four gauge groups $G_k$ with the three Standard Model generations of
quarks and leptons. We assumed that hypercharge magnetic flux is
conserved and that the Yukawa couplings allow all charged fermions to be
massive. Classical CP in the Higgs potential and Yukawa interactions can
remain exact as a non-invertible symmetry even without ordinary CP. It
still forbids CP-odd Higgs and dipole couplings. Our results are summarized as follows.

\begin{trivlist}
\item (i)\enspace
\textit{Quantum realization of generalized CP}\\
The phases $\Omega_3$ and $\Omega_{Y,k}=e^{2\pi i\rho}$ depend only on
the Higgs transformation $X$, not on the choice of fermion rotations
$W_f$ that preserve the Yukawa interactions. A QCD instanton breaks this CP
symmetry when $\Omega_3\ne1$. At $\Omega_3=1$, ordinary CP holds for
integer $\rho$, and noninteger rational $\rho$ requires a non-invertible
wall (Sec.~\ref{sec:cpwall}). If $\rho$ is irrational, there is no finite wall coupled only to
hypercharge flux that can cancel the shift $2\pi\rho$. On closed, oriented
spin four-manifolds, $\Omega_3=1$ and rational $\rho$ are necessary and
sufficient for finite walls. In $G_6$ at $(\theta_3,\theta_Y)=(0,\pi/4)$, an $N=4$ wall realizes
canonical CP in the Standard Model with real Yukawa matrices. An
$N=4$ wall also realizes $\CP_c$ in each of the four 2HDM Yukawa
types in Table~\ref{tab:yukawacp} when all couplings are real. In the Standard Model, the observed CKM phase breaks CP explicitly in
the quark Yukawa interactions, and there is no wall to restore CP.

\item (ii)\enspace
\textit{Two CP symmetries of the Type-X model}\\
Two classical CP symmetries differ on local fields by an internal
symmetry $g$, whose fermion Jacobian determines the relative shift of
the color and hypercharge theta angles. In the Type-X model, $g$
reverses the signs of $H_1$ and the three right-handed charged leptons,
and in $G_6$, $g$ has a non-invertible wall at every $\theta_Y$. Among
the four Yukawa types in Table~\ref{tab:yukawacp}, only Type-X has two
non-invertible CP symmetries with different hypercharge shifts at
$(\theta_3,\theta_Y)=(0,\pi/4)$. The $\CP_c$ wall cancels a $\pi/2$
shift, and once the hypercharge anomaly $\pi$ of $g$ is included, the
$\CP_X$ wall cancels $3\pi/2$ modulo $2\pi$. Both symmetries forbid the
CP-odd Higgs and dipole terms discussed in Sec.~\ref{sec:operators}. For
$\lambda_5>0$, $\CP_X$ preserves each Higgs vacuum and gives $d_e=0$.
Ordinary $\CP_X$ at $\theta_Y=\pi/2$ imposes the same local constraints,
but by Eq.~\eqref{eq:jumps} the non-invertible $\CP_X$ symmetry with
$\rho_X=3/4$ requires $\theta_Y\equiv\pi/4\pmod{\pi}$ in a basis with
real Yukawa matrices. A small deviation $\epsilon=\theta_Y-\pi/4$
multiplies $\Omega_Y$ by $e^{2i\epsilon}$ and breaks the $\rho_X=3/4$ CP
symmetry. Radiative corrections that respect the non-invertible $\CP_X$
symmetry cannot generate a nonzero $\epsilon$, so $\epsilon=0$ is
technically natural in the generalized 't~Hooft sense~\cite{tHooft:1979rat,Cordova:2022ieu}.

\item (iii)\enspace
\textit{Electric charges of magnetic probes}\\
In $G_6$ with $\Omega_3=1$, Eq.~\eqref{eq:pairing} shows that the
hypercharge phase determines, modulo $e$, the sum of the electric
charges of a purely electromagnetic probe in a vacuum and in its CP transform. In the Type-X model with $\lambda_5>0$, the sign reversal $g$ exchanges the two vacua, and its anomaly fixes the difference between
the two charges to $e/2$ modulo $e$ for $m=3$. At $\theta_3=0$ and
$\theta_Y=\pi/4$, this probe carries charge $-e/8$ in one vacuum and
$3e/8$ in the other, modulo $e$ (see Table~\ref{tab:vacua}). The opposite charges $e/8$ and $-3e/8$ do not occur in either vacuum
for $m=3$, so ordinary CP is ruled out. As shown in
Fig.~\ref{fig:cpflux}, each CP wall annihilates the $m=3$ flux state
and therefore has no inverse. The smallest purely electromagnetic flux
transmitted by both walls is $m=12$.
At $\theta_3=0$, the corresponding probe charge is $e/2$ modulo $e$
for $\theta_Y=\pi/4$ and zero modulo $e$ for every $\theta_Y$ that
admits ordinary CP in this model.

These charges refer to an external source of fixed magnetic flux,
whose electric charge follows from the Witten effect. If the theory contains dynamical
monopoles or dyons, their magnetic charges must all be multiples
of four to preserve the magnetic $\Z_4$ symmetry required by both
walls. An $m=3$ monopole would break this symmetry. An $m=12$
monopole carries zero magnetic charge modulo four and is allowed
by this condition. For either CP symmetry to survive, it must also
map each monopole or dyon to a state of the same mass in the
CP-transformed vacuum and preserve their interactions. At the
benchmark angles, the probe calculation gives $q=(n+\tfrac12)e$
with $n\in\Z$ for $m=12$. Whether a concrete UV completion
contains such particles and which values of $n$ occur in their
spectrum are left for future work.

\item (iv)\enspace
\textit{Spontaneous breaking and the CKM
phase}\\
In the Type-X model with real Yukawa couplings, the CKM matrix
has no physical CP-violating phase. 
At $(\theta_3,\theta_Y)=(0,\pi/4)$ in $G_6$, $\CP_c$ exchanges the two
Type-X vacua for $\lambda_5>0$, and $\CP_X$ preserves each of them and
gives $d_e=0$.

In Sec.~\ref{sec:ckmphase}, we considered a real soft term that explicitly
breaks the $\CP_X$ symmetry with $W_Q=\operatorname{diag}(-1,-1,1)$. For generation-dependent quark Yukawa couplings and
the quark rotations of Ref.~\cite{Nebot:2018nqn}, the Higgs vacuum at
$\delta=\pi/8$ generates a physical CKM phase and realistic mixing, with
$|V_{cb}|=0.041$ and $|J|\simeq3.2\times10^{-5}$. The non-invertible
$\CP_c$ symmetry is still exact and exchanges the vacua with Jarlskog
invariants $J$ and $-J$. Since $\CP_X$ is broken explicitly and each vacuum breaks $\CP_c$
spontaneously, an electron EDM is allowed. An
$m=3$ magnetic probe of electric charge $q$ in one vacuum carries
$e/4-q$ modulo $e$ in the CP-conjugate vacuum.

At fixed perturbative quartic couplings, the extra Higgs bosons
cannot decouple in the Type-X example or in the CP-breaking vacua of
Sec.~\ref{sec:ckmphase}. In the Type-X example, the $\Z_2$ symmetry $g$ sends $H_1\to-H_1$ and leaves $H_2$ unchanged. The bilinear $H_1^\dagger H_2$
is odd under $g$, so $m_{12}^2=0$. 
Since $v_1$ and $v_2$ are nonzero,
the vacuum conditions fix the two diagonal Higgs mass parameters.
In the model of Sec.~\ref{sec:ckmphase}, the soft term is allowed, but
Eq.~\eqref{eq:softphase} requires $|m_{12}^2|<\lambda_5v_1v_2$ for
spontaneous CP breaking. 
Its scalar and Yukawa parameters are constrained by neutral meson
mixing, the quark masses and CKM elements, and the measured Higgs
couplings. These constraints and the electron EDM in its two
CP-breaking vacua will be studied elsewhere.

\end{trivlist}

A further question is whether the two Type-X CP walls
discussed in (ii) survive when neutrinos acquire mass.
Appendix~\ref{app:gravitational-phase} shows that both walls survive
at $\theta_3=\theta_{\rm grav}=0$ and $\theta_Y=\pi/4$ when three
right-handed neutrinos couple only to $\widetilde H_2$ through a
real Dirac Yukawa matrix. For Majorana masses described by the
Weinberg operator~\cite{Weinberg:1979sa}, the absence of a light
$\nu_R$ changes the gravitational anomaly coefficient of lepton
number from zero to one per generation. Then, a lepton rephasing that
shifts $\theta_{\rm grav}$ also changes the phase of the Weinberg operator coefficient. We leave for future work the conditions that the Weinberg operator
coefficient and $\theta_{\rm grav}$ must satisfy for CP invariance.

\begin{acknowledgments}
H.O. was supported by JSPS KAKENHI Grant Numbers JP25H01539 and JP26K07087.
\end{acknowledgments}

\appendix

\section{Fermion measure and vacuum angles}
\label{app:measure}

In this appendix, we derive the CP phase of the path-integral weight.
Appendix~\ref{app:flux-units} determines the unit of hypercharge flux
and the topological charges for each global form $G_k$. The fermion
measure and theta terms are combined in
Appendix~\ref{app:fermion-measure} to obtain $\Omega_3$ from a color
instanton and $\Omega_{Y,k}$ from a background with hypercharge flux.
In Appendix~\ref{app:gravitational-phase}, we show how a gravitational
Chern-Simons term cancels the phase from moving the Type-X wall and how
Dirac neutrino masses change the gravitational CP condition.
Appendix~\ref{app:vacuum-angles} uses the Witten effect to derive the
charge sum and the strong CP angle relation for CP-related vacua, as
well as the charge difference between configurations related by an
internal symmetry.

\subsection{Hypercharge flux quantization and topological charges}
\label{app:flux-units}

The hypercharge theta angle $\theta_{Y,k}$ is the coefficient of an
integer topological charge, which depends on the smallest hypercharge
flux allowed in each global form $G_k$ of the Standard Model gauge
group. Around a Dirac string in $G_k$, a gauge transformation need only
return to the identity up to a power of $h_6^r$, where $r=6/k$ and
$h_6=(e^{2\pi i/3}\mathbf1_3,-\mathbf1_2,e^{i\pi/3})$~\cite{Tong:2017oea}.
Its $U(1)_{6Y}$ phase can shift by $2\pi/k$ and the $U(1)_{6Y}$ gauge
field is $A/6$, so the smallest positive flux of $F=\dd A$ is
$6(2\pi/k)=2\pi r$ (with the color and weak center fluxes required by
the quotient). This equals $2\pi$ for $G_6$ and $12\pi$ for the direct
product $G_1$.

On a closed spin four-manifold, the integral flux class $F/(2\pi r)$
has even self-intersection, so the integer topological charge
multiplying $\theta_{Y,k}$ is
\begin{align*}
\nu_r=\frac12\int\frac{F}{2\pi r}\wedge\frac{F}{2\pi r}
     =\frac{\nu}{r^2}\quad
     \text{with}\quad
\nu=\frac{1}{8\pi^2}\int F\wedge F .
\end{align*}

We next write a gauge transformation as $(g_c,g_w,e^{i\alpha})$ to
define integer color and weak topological charges in this flux
background.
Multiplying it by $h_6$ leaves $e^{-2i\alpha}g_c$ and $e^{3i\alpha}g_w$
unchanged. These combinations thus define $U(3)$ and $U(2)$
connections for every $G_k$. Their curvatures include the hypercharge contributions:
\begin{align*}
\mathcal F_3=\mathcal F_c-\tfrac13F\mathbf1_3,\qquad
\mathcal F_2=\mathcal F_w+\tfrac12F\mathbf1_2 .
\end{align*}
The second Chern number of each connection is given by
\begin{align}
C_i=\frac{1}{8\pi^2}\int
\big[(\tr\mathcal F_i)\wedge(\tr\mathcal F_i)
-\tr(\mathcal F_i\wedge\mathcal F_i)\big]\in\Z ,
\label{eq:chern}
\end{align}
with $i=2,3$.
At $F=0$, they reduce to the color and weak instanton numbers in our
sign convention.

Including the gauge-singlet Dirac index $\widehat A$, the topological
action is determined by
\begin{align}
S_{\rm top}=\theta_3 C_3+\theta_2 C_2+
\theta_{Y,k}\nu_r+\theta_{\rm grav}\widehat A ,
\label{eq:top}
\end{align}
where $\theta_{Y,6}=\theta_Y$.

\subsection{From fermion zero modes to the CP phase}
\label{app:fermion-measure}

For one generation of $f=Q,u,d,L,e$, the Dirac index counts the net
chirality of the zero modes in a given background~\cite{Eguchi:1980jx}:
\begin{align}
I_f=\frac{1}{8\pi^2}\int\tr_f
  (\mathcal F_f^{\mathrm{tot}}\wedge\mathcal F_f^{\mathrm{tot}})
  +d_f\widehat A .
\label{eq:index}
\end{align}
The trace includes all $d_f$ color and weak components.
For $e_R$, the curvature is $-F$, so $I_e=\nu+\widehat A$. 
On $Q_L$, $\mathcal F_3$ acts on the color index and
$\mathcal F_2$ on the weak index, so
$\mathcal F_Q^{\mathrm{tot}}=\mathcal F_3\otimes\mathbf1_2
+\mathbf1_3\otimes\mathcal F_2$. The hypercharge parts
$-F\mathbf1_3/3$ of $\mathcal F_3$ and $F\mathbf1_2/2$ of
$\mathcal F_2$ add to $F\mathbf1_6/6$, as required by $Y_Q=1/6$.

For $Q_L$, the trace over color and weak indices is
\begin{align*}
\tr\bigl(\mathcal F_Q^{\mathrm{tot}}\wedge\mathcal F_Q^{\mathrm{tot}}\bigr)
&=2\tr(\mathcal F_3\wedge\mathcal F_3)
  +3\tr(\mathcal F_2\wedge\mathcal F_2)\\
&\quad+2(\tr\mathcal F_3)\wedge(\tr\mathcal F_2).
\end{align*}
Equation~\eqref{eq:chern} gives
$\int\tr(\mathcal F_i\wedge\mathcal F_i)/(8\pi^2)=\nu-C_i$ for $i=2,3$.
With $\tr\mathcal F_3=-F$, $\tr\mathcal F_2=F$, and the gravitational
contribution $6\widehat A$, we obtain
\begin{align*}
I_Q &=2(\nu-C_3)+3(\nu-C_2)-2\nu+6\widehat A\\
    &=-2C_3-3C_2+3\nu+6\widehat A ,
\end{align*}
as listed in Table~\ref{tab:indices}.

For each zero mode of a multiplet $f$, the three generations rotate by
$W_f$. With $E_f=\det W_f$, a left-handed multiplet gives a factor of
$E_f^{I_f}$ in the path-integral measure and a right-handed one gives
$E_f^{-I_f}$. The product over all fermion multiplets is the Jacobian
$J_W$. Using the indices in Table~\ref{tab:indices} and the determinant
ratios $\xi_f$ defined in Eq.~\eqref{eq:phases}, we find
\begin{align}
J_W&=\frac{E_Q^{I_Q}E_L^{I_L}}{E_u^{I_u}E_d^{I_d}E_e^{I_e}}
\notag\\
&=\left(\frac{\xi_u}{\xi_d}\right)^{C_3}
  \left(\frac{\xi_d\xi_e}{\xi_u^2}\right)^\nu
\times(E_Q^3 E_L)^{-C_2}
  \left(\frac{E_Q^6 E_L^2}{E_u^3 E_d^3 E_e}\right)^{\widehat A}.
\label{eq:jac}
\end{align}

Since CP reverses the orientation, $S_{\mathrm{top}}$ and every $I_f$
change sign. The theta-term weight acquires a factor of
$e^{-2iS_{\mathrm{top}}}$, and the fermion rotation on the reflected
background contributes $J_W^{-1}$. The Yukawa interactions allow us to
multiply $W_f$ by a common phase $e^{i\theta_L}$ for the leptons and
$e^{i\theta_B/3}$ for the quarks, which shifts the Jacobian from $J_W$
to $J'_W$. These phases cancel in each $\xi_f$, but
Table~\ref{tab:indices} gives
\begin{align*}
\frac{J'_W}{J_W}
&=e^{3i\theta_L(I_L-I_e)+i\theta_B(I_Q-I_u-I_d)}\\
&=e^{3i\theta_L\widehat A-3i(\theta_L+\theta_B)C_2}.
\end{align*}
We can choose $\theta_L$ to cancel the gravitational phase and then
$\theta_B$ to cancel the remaining weak phase. With
these choices, the path-integral weight acquires the phase:
\begin{align*}
\frac{\mathcal W_{\mathrm{CP}}}{\mathcal W}
=\Omega_3^{-C_3}\Omega_{Y,k}^{-\nu_r}
\end{align*}
under CP where $\Omega_3$ and $\Omega_{Y,k}$ are
given in Eqs.~\eqref{eq:invariants} and~\eqref{eq:othergroups}.
The factor $r^2$ in the latter equation occurs because the indices
contain $\nu=r^2\nu_r$, whereas $\theta_{Y,k}$ multiplies $\nu_r$.

For a pure color instanton with $C_3=1$, the path-integral weight
acquires the phase $\Omega_3^{-1}$ under CP. For a background in which only the hypercharge phase appears, we take
$S^2\times S^2$ with one unit of hypercharge flux through each sphere.
We write $F/(2\pi r)=x+y$, where $x$ and $y$ are the normalized flux
forms on the two spheres. They satisfy $x\wedge x=y\wedge y=0$ and
$\int x\wedge y=1$. Then
$\nu_r=\tfrac12\int(x+y)\wedge(x+y)=1$, and the choice
$\mathcal F_2=\operatorname{diag}(F,0)$,
$\mathcal F_3=\operatorname{diag}(-F,0,0)$ gives $C_2=C_3=0$ by
Eq.~\eqref{eq:chern}, so the CP phase is $\Omega_{Y,k}^{-1}$. Ordinary
CP requires both weight ratios to equal one.

The wall in Eq.~\eqref{eq:wall} couples only to $F/r$ and leaves the
weight of the pure color instanton unchanged. A local color
Chern-Simons term on the wall also leaves this weight unchanged, as
we show below. Let $c_3$ be the integrand of Eq.~\eqref{eq:chern} for
$i=3$, so that $C_3=\int c_3$, and let $\omega_3$ be the Chern-Simons
form of the $U(3)$ connection $\mathcal A_3$:
\begin{align}
\omega_3&=\frac{1}{4\pi}\Bigl[(\tr\mathcal A_3)\wedge\dd(\tr\mathcal A_3)
-\tr\Bigl(\mathcal A_3\wedge\dd\mathcal A_3
+\tfrac23\mathcal A_3^3\Bigr)\Bigr],
\label{eq:cs3}
\end{align}
which satisfies $\dd\omega_3=2\pi c_3$. A wall term
$k_{\mathrm{CS}}\int_{M_3}\omega_3$ is invariant under large gauge
transformations of $\mathcal A_3$ only for integer
$k_{\mathrm{CS}}$~\cite{Witten:1988hf}. Moving the wall across a unit
color instanton then changes its contribution by
$e^{2\pi ik_{\mathrm{CS}}}=1$, so such a term cannot cancel
$\Omega_3\neq1$, and the color phase must satisfy $\Omega_3=1$.

When $\Omega_3=1$, CP can still shift the color angle by
$2\pi k_{\mathrm{CS}}$ with $k_{\mathrm{CS}}\in\Z$, that is,
$2\theta_3+\arg(\xi_u/\xi_d)=2\pi k_{\mathrm{CS}}$. On a closed
manifold, this shift gives $e^{-2\pi ik_{\mathrm{CS}}C_3}=1$. When the
wall moves from $M_3$ to $M_3'$ and sweeps out a region $\mathcal V$
with $\partial\mathcal V=M_3-M_3'$, however, the bulk weight acquires
$e^{-2\pi ik_{\mathrm{CS}}\int_{\mathcal V}c_3}$. Since $\mathcal V$ has
a boundary, $\int_{\mathcal V}c_3$ need not be an integer, and this
phase depends on the position of the wall. The contact term included in
Sec.~\ref{sec:cpwall} is
$S^{(3)}_{M_3}=-k_{\mathrm{CS}}\int_{M_3}\omega_3$. By Stokes' theorem,
$S^{(3)}_{M_3'}-S^{(3)}_{M_3}=2\pi k_{\mathrm{CS}}\int_{\mathcal V}c_3$,
which cancels the bulk phase in the same way as the hypercharge term in
Eq.~\eqref{eq:localM3}. This term is a local functional of the bulk
gauge fields and adds no degrees of freedom on the wall. It is
therefore invertible and does not contribute to the non-invertibility
of the wall, which comes only from $\hat a$ and $\hat b$. Once
$\Omega_3=1$, the wall can cancel a rational hypercharge shift.

Consider the two CP transformations in Eq.~\eqref{eq:relativecp}, which
preserve the same Higgs potential and Yukawa interactions. The first
acts as $H\mapsto XH^*$ with fermion rotations $W_f$, and applying an
internal symmetry $g$ after it produces the second, $H\mapsto X'H^*$
with $W'_f$. Then $g$ rotates multiplet $f$ by $W'_f W_f^\dagger$, with
Jacobian $J_g=J_{W'}/J_W$ on the original background. In the second CP
transformation, $g$ acts on the reflected background, where the
topological charges reverse sign, so the path-integral weight for $X'$
is $J_g^{-1}$ times that for $X$.

If $g$ reverses the signs of $n_f$ generations of multiplet $f$, its
determinant on $f$ is $(-1)^{n_f}$, and Eq.~\eqref{eq:jac} gives
\begin{align}
J_g&=(-1)^{(n_u+n_d)C_3+(n_Q+n_L)C_2}
\notag\\[-2pt]
&\quad\times(-1)^{(n_Q+n_L+n_d+n_e)r^2\nu_r}
\notag\\[-2pt]
&\quad\times(-1)^{(n_u+n_d+n_e)\widehat A}.
\label{eq:fullsign}
\end{align}
In Type~X, the only fermions that change sign are the three
right-handed charged leptons ($n_e=3$, all other $n_f=0$). Since
$\widehat A$ is even, Eq.~\eqref{eq:fullsign} gives $J_g=(-1)^\nu$ in
$G_6$, which is $-1$ for $\nu=1$ and $1$ for a pure weak instanton.

For odd $n_Q+n_L$, we can remove the weak-instanton factor $(-1)^{C_2}$
from $J_g$ by combining $g$ with the overall quark sign flip
($\theta_B=3\pi$), whose Jacobian is $e^{-9i\pi C_2}=(-1)^{C_2}$. The
Yukawa interactions are invariant under this flip, and the combined
transformation still squares to the identity on fermions.

\subsection{Gravitational phase on the wall}
\label{app:gravitational-phase}

On a closed spin four-manifold, $\widehat A=\int\widehat A_4$ is even
and $e^{3\pi i\widehat A}=1$ for the Type-X sign reversal. Moving a wall
applies $g$ only to the region $\mathcal V$ between its old and new
positions. Because $\partial\mathcal V\neq\emptyset$,
$\int_{\mathcal V}\widehat A_4$ need not be an even integer, and the
gravitational phase in the Jacobian can be nontrivial. We cancel it with
a gravitational Chern-Simons term on $M_3$, defined through an auxiliary
spin four-manifold $\mathcal{X}$ with $\partial\mathcal{X}=M_3$ and a
product metric near the boundary~\cite{Witten:2015aba},
\begin{align}
e^{i\mathrm{CS}_{\mathrm{grav}}(M_3)}
 =\exp\!\left(i\pi\int_{\mathcal{X}}\widehat A_4\right),
\label{eq:gravcs}
\end{align}
where $\widehat A_4=-p_1(T\mathcal{X})/24$ and $p_1(T\mathcal{X})$ is
the first Pontryagin form. For any two extensions $\mathcal{X}_1$ and
$\mathcal{X}_2$ with the same metric and spin structure on $M_3$, gluing
$\mathcal{X}_1$ to $\mathcal{X}_2$ with opposite orientation along $M_3$
gives a closed spin four-manifold $\mathcal{Y}$ with even
$\widehat A(\mathcal{Y})$. Their phase ratio is
$e^{i\pi\widehat A(\mathcal{Y})}=1$, so Eq.~\eqref{eq:gravcs} does not
depend on $\mathcal{X}$.

Let us take $g$ to act on all three generations of $e_R$ as
$e_R\mapsto e^{-i\pi}e_R$. Since $e_R$ is right-handed, its Jacobian on
$\mathcal V$ is
$\exp[3\pi i(\nu_{\mathcal V}+\int_{\mathcal V}\widehat A_4)]$, where
$\nu_{\mathcal V}=\int_{\mathcal V}F\wedge F/(8\pi^2)$. With
$\partial\mathcal V=M_3-M_3'$, the gauge wall at $\rho=-3/2$
($p/N=1/2$, $s=-2$) and $+3\,\mathrm{CS}_{\mathrm{grav}}$ contribute
$-3\pi(\nu_{\mathcal V}+\int_{\mathcal V}\widehat A_4)$ to
$S_{M_3'}-S_{M_3}$, so $e^{i(S_{M_3'}-S_{M_3})}$ cancels the Jacobian. 
Writing the same sign reversal as $e_R\mapsto e^{+i\pi}e_R$
leaves the phase on a closed spin four-manifold unchanged but flips the
sign of the exponent on $\mathcal V$. In that case, the Jacobian is
canceled by the gauge wall with $\rho=+3/2$ ($s=1$) and
$-3\,\mathrm{CS}_{\mathrm{grav}}$.

To include Dirac neutrino masses, we add three right-handed neutrinos whose Yukawa couplings preserve the chosen
classical CP transformation and give a full-rank Dirac mass matrix.
Since they are gauge singlets, the color and hypercharge CP phases do
not change. Their index is $I_{\nu_R}=\widehat A$, so the CP rotation
$W_\nu$ contributes $E_\nu^{-\widehat A}$ to Eq.~\eqref{eq:jac}, where
$E_\nu=\det W_\nu$. With $\xi_\nu=E_\nu/E_L$, the gravitational phase
becomes $\Omega_{\mathrm{grav}}^{-\widehat A}$, where
\begin{align}
\Omega_{\mathrm{grav}}
 &=e^{2i\theta_{\mathrm{grav}}}
   \frac{E_Q^6 E_L^2}{E_u^3 E_d^3 E_e E_\nu}\notag\\
 &=e^{2i\theta_{\mathrm{grav}}}
   \left(\frac{\xi_d}{\xi_u}\right)^3\frac{\xi_e}{\xi_\nu}.
\label{eq:diracgrav}
\end{align}
Per generation, $\nu_L$, $e_L$, and $e_R$ contribute $1+1-1=1$ to the
lepton-number gravitational anomaly, and $\nu_R$ contributes $-1$. With
this anomaly canceled, a common lepton-number rotation leaves
$\Omega_{\mathrm{grav}}$ unchanged. For the wall in Eq.~\eqref{eq:wall}
with only quantized gravitational counterterms, $c_-\in\tfrac12\Z$, so
the wall gives no gravitational phase on a closed spin four-manifold. 
Then, a wall requires
$\Omega_{\mathrm{grav}}^{-\widehat A}=1$ on every closed spin
four-manifold. Since $\widehat A$ is even and equals $2$ on a K3
surface, this holds if and only if $\Omega_{\mathrm{grav}}^2=1$. Walls
with $c_-\notin\tfrac12\Z$ can contribute an extra gravitational phase.

In the Type-X example at $\theta_3=0$, $\theta_Y=\pi/4$, and
$\theta_{\mathrm{grav}}=0$, both non-invertible CP walls remain exact
when three right-handed neutrinos couple only to $\widetilde H_2$
through a real Dirac Yukawa matrix. Since $\CP_c$ and $\CP_X$ act the
same way on $L_L$ and $H_2$, we can take $W_\nu=\mathbf1_3$ for both.
For the fermion rotations of Sec.~\ref{sec:typex},
$\xi_u=\xi_d=\xi_\nu=1$, and Eq.~\eqref{eq:diracgrav} gives
$\Omega_{\mathrm{grav}}=\xi_e$, which equals $+1$ for $\CP_c$ and $-1$
for $\CP_X$. In both cases, $\Omega_{\mathrm{grav}}^2=1$, so
$\Omega_{\mathrm{grav}}^{-\widehat A}=1$ on every closed spin
four-manifold.

\subsection{Vacuum angles and probe charges}
\label{app:vacuum-angles}

We assume that all charged fermions are massive at the Higgs
configuration $z$. The Witten effect in Eq.~\eqref{eq:dyon} expresses
the probe charge $q(z)$ through the electromagnetic angle
$\theta_{\mathrm{em}}(z)$. This angle depends on the gauge theta
angles and on the phases $\beta_f(z)=\arg\det M_f(z)$ of the
charged-fermion mass matrices. For a purely electromagnetic background in $G_6$, we have
$\mathcal F_c=0$ and $\mathcal F_w=F\sigma_3/2$, so
$\mathcal F_3=-F\mathbf1_3/3$ and
$\mathcal F_2=\mathcal F_w+F\mathbf1_2/2=\operatorname{diag}(F,0)$.
Equation~\eqref{eq:chern} gives $C_3=\nu-\nu/3=2\nu/3$ and
$C_2=\nu-\nu=0$. Note that a baryon-number rotation shifts $\theta_2$
without an electromagnetic anomaly. Above the confinement scale,
including the $\theta_3 C_3=\tfrac23\theta_3\nu$ term generalizes
Eq.~\eqref{eq:em} to
\begin{align}
\theta_{\mathrm{em}}(z)
 =\theta_Y+\tfrac23\theta_3
  +\tfrac43\beta_u(z)+\tfrac13\beta_d(z)+\beta_e(z).
\label{eq:emtheta3}
\end{align}
As in Sec.~\ref{sec:charges}, the $\beta_f$ terms arise from the
electromagnetic anomaly when we rephase the right-handed fermions to
make each $\det M_f(z)$ real and positive.

Ordinary CP leaves the magnetic flux $m$ invariant and changes the sign
of the electric charge, so the sum $q(z)+q(z')$ for the same probe in
the Higgs backgrounds $z$ and $z'=Xz^*$ must vanish modulo $e$.
Equation~\eqref{eq:phases} implies
$e^{i[\beta_u(z)+\beta_u(z')]}=\xi_u^{-1}$,
$e^{i[\beta_d(z)+\beta_d(z')]}=\xi_d$, and
$e^{i[\beta_e(z)+\beta_e(z')]}=\xi_e$, where $F_u=(\det M_u)^*$ gives
the inverse on $\xi_u$. A purely electromagnetic probe has $m\in3\Z$. 
Since the phase
$e^{-2\pi i[q(z)+q(z')]/e}$ is independent of the arbitrary integer
electric charges, the gauge angles contribute
$e^{im(2\theta_Y+4\theta_3/3)}$, and the mass determinant phases
contribute $\xi_u^{-4m/3}\xi_d^{m/3}\xi_e^m$. By
Eq.~\eqref{eq:invariants}, their product gives
\begin{align}
\exp\!\left[-2\pi i\,\frac{q(z)+q(z')}{e}\right]
=\Omega_Y^{\,m}\Omega_3^{\,2m/3}.
\label{eq:pairingtheta3}
\end{align}
For $\Omega_3=1$, this reproduces Eq.~\eqref{eq:pairing} at general
$\theta_3$. For $\Omega_3\ne1$, Eq.~\eqref{eq:pairingtheta3} applies to
a Higgs configuration and its classical CP transform in the broken
electroweak phase at $\mu\gg\Lambda_{\mathrm{QCD}}$, where
$\theta_{\mathrm{em}}$ is evaluated in the quark theory.

For an internal symmetry $g$, let us define
$\Delta\beta_f=\beta_f(gz)-\beta_f(z)$ at Higgs configurations where
all charged fermions are massive. The gauge-angle contribution
$\theta_Y+2\theta_3/3$ cancels in
$\Delta\theta_{\rm em}=\theta_{\rm em}(gz)-\theta_{\rm em}(z)$.
Equations~\eqref{eq:em} and~\eqref{eq:dyon} give the charge
difference for $m\in3\Z$,
\begin{align}
e^{-2\pi i[q(gz)-q(z)]/e}
&=e^{im\Delta\theta_{\rm em}}\notag\\
&=e^{im(2\Delta\beta_u+\Delta\beta_d+\Delta\beta_e)}\notag\\
&\quad\times e^{-i(2m/3)(\Delta\beta_u+\Delta\beta_d)}.
\label{eq:unitchargedifference}
\end{align}
The two factors arise by writing the quark contribution
$\tfrac43\Delta\beta_u+\tfrac13\Delta\beta_d$ as
$2\Delta\beta_u+\Delta\beta_d-\tfrac23(\Delta\beta_u+\Delta\beta_d)$. 
When $g$ relates two CP transformations, the factors are the
hypercharge and color ratios in Eq.~\eqref{eq:relativecp} raised
to $m$ and $2m/3$, respectively. 
If $g$ changes the phase of $\det(M_u M_d)$, the Higgs configurations
$z$ and $gz$ have different values of $\bar\theta_3$ at fixed
$\theta_3$. In this case, Eq.~\eqref{eq:unitchargedifference}
compares the probe charges above the QCD confinement scale.
QCD effects can give the two configurations different energies. 
In the Type-X model, $g$ leaves the quark mass matrices unchanged
and reverses the sign of $\det M_e$. This gives
$\Delta\theta_{\rm em}\equiv\pi\pmod{2\pi}$. For $m=3$, the charge
difference is then given by
\begin{align}
    \frac{q(gz)-q(z)}{e}\equiv-\frac{3}{2}\equiv \frac{1}{2}\pmod 1.
\end{align}

To determine the physical strong CP angle $\bar\theta_3$, we set the
weak and hypercharge field strengths to zero and take $\widehat A=0$.
The indices of the right-handed up and down quarks then reduce to
$I_u=I_d=-C_3$. Rephasing the quarks to make both mass determinants
real and positive multiplies the path-integral weight by
$e^{-i(\beta_u+\beta_d)C_3}$. This gives
$\bar\theta_3=\theta_3-\beta_u-\beta_d$.
For a Higgs vacuum $z$ and its image $z'=Xz^*$ under CP,
Eq.~\eqref{eq:phases} gives
\begin{align}
e^{i[\bar\theta_3(z)+\bar\theta_3(z')]}=\Omega_3 .
\label{eq:strongpair}
\end{align}
For $\Omega_3=1$, this relation gives
$\bar\theta_3(z')\equiv-\bar\theta_3(z)\pmod{2\pi}$.
If CP preserves the vacuum, the two values coincide, so
$\bar\theta_3$ must be either $0$ or $\pi$ modulo $2\pi$.
In the Type-X example of Table~\ref{tab:vacua}, $\theta_3=0$ and
the quark determinant phases satisfy $\beta_u+\beta_d=0$ in each
vacuum. Thus $\bar\theta_3=0$ in both vacua.

\section{Finite CP walls and magnetic flux}
\label{app:walls}

In this appendix, we show that a finite wall can cancel a hypercharge
angle shift $2\pi\rho$ only for rational $\rho$ and determine which
magnetic fluxes it can transmit.

Let us take $G_6$. For general
$G_k$, we replace $F$ by $F/r$. The wall excitations are point-like
states localized on $M_3$, analogous to the anyons of a quantum Hall
system. Two excitations have the same type if they differ by a
particle of integer charge created locally on the wall. We say that
the wall transmits a magnetic probe if the probe crosses $M_3$
without leaving an excitation.

To cancel the bulk shift, the wall must have the Hall
response~\cite{Cheng:2022nji}
\begin{align}
S_{\mathrm{resp}}=-\frac{\sigma_H}{4\pi}\int_{M_3} A\wedge\dd A,
\qquad \sigma_H\equiv\rho\pmod 1 .
\label{eq:hallresponse}
\end{align}
As in the quantum Hall effect, a hypercharge flux line of $2\pi$ that
pierces $M_3$ binds an excitation $e_\Phi$ with charge
$-\sigma_H\equiv-\rho$ modulo one under $A$. This is a charge on the
wall, not the electric charge $q$ of a four-dimensional probe. A flux
line of $-2\pi$ removes $e_\Phi$ up to a local particle. A probe with
flux $m$ therefore leaves a single excitation type with charge
$-m\rho$ modulo one when it crosses the wall. For irrational $\rho$,
these charges differ for all $m=1,2,\dots$, and the wall would need
infinitely many excitation types. A finite wall thus requires
rational $\rho$.

For $\rho\equiv p/N\pmod 1$ with coprime integers $p$ and $N>0$, the
charge left by the probe is $-mp/N$ modulo one. Local particles carry
integer charge and cannot cancel this fractional part, so the wall
transmits the probe only if $N$ divides $m$. This condition holds for
every finite wall that cancels the shift, not only for
Eq.~\eqref{eq:wall}. For $N>1$, every such wall annihilates the
unit-flux state, so the non-invertibility in
Table~\ref{tab:quantumcp} does not depend on the choice of wall. The
wall in Eq.~\eqref{eq:wall} transmits every $m\in N\Z$ by
Eq.~\eqref{eq:fluxconstraint}.

A wall can also transmit fewer fluxes. 
We add two compact $U(1)$
gauge fields $\hat a'$ and $\hat b'$ with
\begin{align}
S_{\mathrm{add}}=\frac{1}{2\pi}\int_{M_3}\hat a'\wedge
\bigl(D\,\dd\hat b'+F\bigr),\qquad D\in\Z_{>0},
\label{eq:additionalflux}
\end{align}
which leaves $\sigma_H$ unchanged because varying $\hat b'$ gives
$\dd\hat a'=0$. Varying $\hat a'$ gives $D\,\dd\hat b'=-F$, so $D$
must also divide $m$. With $D=2$, even an ordinary CP wall with $N=1$
annihilates states with odd $m$. A CP symmetry is non-invertible when
no wall that cancels its shift transmits all fluxes, which is the
case for $N>1$.

\bibliographystyle{apsrev4-2}
\bibliography{ref}

\begin{thebibliography}{49}%
\makeatletter
\providecommand \@ifxundefined [1]{%
 \@ifx{#1\undefined}
}%
\providecommand \@ifnum [1]{%
 \ifnum #1\expandafter \@firstoftwo
 \else \expandafter \@secondoftwo
 \fi
}%
\providecommand \@ifx [1]{%
 \ifx #1\expandafter \@firstoftwo
 \else \expandafter \@secondoftwo
 \fi
}%
\providecommand \natexlab [1]{#1}%
\providecommand \enquote  [1]{``#1''}%
\providecommand \bibnamefont  [1]{#1}%
\providecommand \bibfnamefont [1]{#1}%
\providecommand \citenamefont [1]{#1}%
\providecommand \href@noop [0]{\@secondoftwo}%
\providecommand \href [0]{\begingroup \@sanitize@url \@href}%
\providecommand \@href[1]{\@@startlink{#1}\@@href}%
\providecommand \@@href[1]{\endgroup#1\@@endlink}%
\providecommand \@sanitize@url [0]{\catcode `\\12\catcode `\$12\catcode `\&12\catcode `\#12\catcode `\^12\catcode `\_12\catcode `\%12\relax}%
\providecommand \@@startlink[1]{}%
\providecommand \@@endlink[0]{}%
\providecommand \url  [0]{\begingroup\@sanitize@url \@url }%
\providecommand \@url [1]{\endgroup\@href {#1}{\urlprefix }}%
\providecommand \urlprefix  [0]{URL }%
\providecommand \Eprint [0]{\href }%
\providecommand \doibase [0]{https://doi.org/}%
\providecommand \selectlanguage [0]{\@gobble}%
\providecommand \bibinfo  [0]{\@secondoftwo}%
\providecommand \bibfield  [0]{\@secondoftwo}%
\providecommand \translation [1]{[#1]}%
\providecommand \BibitemOpen [0]{}%
\providecommand \bibitemStop [0]{}%
\providecommand \bibitemNoStop [0]{.\EOS\space}%
\providecommand \EOS [0]{\spacefactor3000\relax}%
\providecommand \BibitemShut  [1]{\csname bibitem#1\endcsname}%
\let\auto@bib@innerbib\@empty
\bibitem [{\citenamefont {Lee}(1973)}]{Lee:1973iz}%
  \BibitemOpen
  \bibfield  {author} {\bibinfo {author} {\bibfnamefont {T.~D.}\ \bibnamefont {Lee}},\ }\href {https://doi.org/10.1103/PhysRevD.8.1226} {\bibfield  {journal} {\bibinfo  {journal} {Phys. Rev. D}\ }\textbf {\bibinfo {volume} {8}},\ \bibinfo {pages} {1226} (\bibinfo {year} {1973})}\BibitemShut {NoStop}%
\bibitem [{\citenamefont {Branco}\ \emph {et~al.}(2012)\citenamefont {Branco}, \citenamefont {Ferreira}, \citenamefont {Lavoura}, \citenamefont {Rebelo}, \citenamefont {Sher},\ and\ \citenamefont {Silva}}]{Branco:2011iw}%
  \BibitemOpen
  \bibfield  {author} {\bibinfo {author} {\bibfnamefont {G.~C.}\ \bibnamefont {Branco}}, \bibinfo {author} {\bibfnamefont {P.~M.}\ \bibnamefont {Ferreira}}, \bibinfo {author} {\bibfnamefont {L.}~\bibnamefont {Lavoura}}, \bibinfo {author} {\bibfnamefont {M.~N.}\ \bibnamefont {Rebelo}}, \bibinfo {author} {\bibfnamefont {M.}~\bibnamefont {Sher}},\ and\ \bibinfo {author} {\bibfnamefont {J.~P.}\ \bibnamefont {Silva}},\ }\href {https://doi.org/10.1016/j.physrep.2012.02.002} {\bibfield  {journal} {\bibinfo  {journal} {Phys. Rept.}\ }\textbf {\bibinfo {volume} {516}},\ \bibinfo {pages} {1} (\bibinfo {year} {2012})},\ \Eprint {https://arxiv.org/abs/1106.0034} {arXiv:1106.0034 [hep-ph]} \BibitemShut {NoStop}%
\bibitem [{\citenamefont {Ivanov}(2008)}]{Ivanov:2007de}%
  \BibitemOpen
  \bibfield  {author} {\bibinfo {author} {\bibfnamefont {I.~P.}\ \bibnamefont {Ivanov}},\ }\href {https://doi.org/10.1103/PhysRevD.77.015017} {\bibfield  {journal} {\bibinfo  {journal} {Phys. Rev. D}\ }\textbf {\bibinfo {volume} {77}},\ \bibinfo {pages} {015017} (\bibinfo {year} {2008})},\ \Eprint {https://arxiv.org/abs/0710.3490} {arXiv:0710.3490 [hep-ph]} \BibitemShut {NoStop}%
\bibitem [{\citenamefont {Ferreira}\ \emph {et~al.}(2009)\citenamefont {Ferreira}, \citenamefont {Haber},\ and\ \citenamefont {Silva}}]{Ferreira:2009wh}%
  \BibitemOpen
  \bibfield  {author} {\bibinfo {author} {\bibfnamefont {P.~M.}\ \bibnamefont {Ferreira}}, \bibinfo {author} {\bibfnamefont {H.~E.}\ \bibnamefont {Haber}},\ and\ \bibinfo {author} {\bibfnamefont {J.~P.}\ \bibnamefont {Silva}},\ }\href {https://doi.org/10.1103/PhysRevD.79.116004} {\bibfield  {journal} {\bibinfo  {journal} {Phys. Rev. D}\ }\textbf {\bibinfo {volume} {79}},\ \bibinfo {pages} {116004} (\bibinfo {year} {2009})},\ \Eprint {https://arxiv.org/abs/0902.1537} {arXiv:0902.1537 [hep-ph]} \BibitemShut {NoStop}%
\bibitem [{\citenamefont {Gunion}\ and\ \citenamefont {Haber}(2005)}]{Gunion:2005ja}%
  \BibitemOpen
  \bibfield  {author} {\bibinfo {author} {\bibfnamefont {J.~F.}\ \bibnamefont {Gunion}}\ and\ \bibinfo {author} {\bibfnamefont {H.~E.}\ \bibnamefont {Haber}},\ }\href {https://doi.org/10.1103/PhysRevD.72.095002} {\bibfield  {journal} {\bibinfo  {journal} {Phys. Rev. D}\ }\textbf {\bibinfo {volume} {72}},\ \bibinfo {pages} {095002} (\bibinfo {year} {2005})},\ \Eprint {https://arxiv.org/abs/hep-ph/0506227} {arXiv:hep-ph/0506227} \BibitemShut {NoStop}%
\bibitem [{\citenamefont {Ferreira}\ and\ \citenamefont {Silva}(2010)}]{Ferreira:2010bm}%
  \BibitemOpen
  \bibfield  {author} {\bibinfo {author} {\bibfnamefont {P.~M.}\ \bibnamefont {Ferreira}}\ and\ \bibinfo {author} {\bibfnamefont {J.~P.}\ \bibnamefont {Silva}},\ }\href {https://doi.org/10.1140/epjc/s10052-010-1384-5} {\bibfield  {journal} {\bibinfo  {journal} {Eur. Phys. J. C}\ }\textbf {\bibinfo {volume} {69}},\ \bibinfo {pages} {45} (\bibinfo {year} {2010})},\ \Eprint {https://arxiv.org/abs/1001.0574} {arXiv:1001.0574 [hep-ph]} \BibitemShut {NoStop}%
\bibitem [{\citenamefont {Choi}\ \emph {et~al.}(2023)\citenamefont {Choi}, \citenamefont {Lam},\ and\ \citenamefont {Shao}}]{Choi:2022rfe}%
  \BibitemOpen
  \bibfield  {author} {\bibinfo {author} {\bibfnamefont {Y.}~\bibnamefont {Choi}}, \bibinfo {author} {\bibfnamefont {H.~T.}\ \bibnamefont {Lam}},\ and\ \bibinfo {author} {\bibfnamefont {S.-H.}\ \bibnamefont {Shao}},\ }\href {https://doi.org/10.1103/PhysRevLett.130.131602} {\bibfield  {journal} {\bibinfo  {journal} {Phys. Rev. Lett.}\ }\textbf {\bibinfo {volume} {130}},\ \bibinfo {pages} {131602} (\bibinfo {year} {2023})},\ \Eprint {https://arxiv.org/abs/2208.04331} {arXiv:2208.04331 [hep-th]} \BibitemShut {NoStop}%
\bibitem [{\citenamefont {Choi}\ \emph {et~al.}(2022)\citenamefont {Choi}, \citenamefont {Lam},\ and\ \citenamefont {Shao}}]{Choi:2022jqy}%
  \BibitemOpen
  \bibfield  {author} {\bibinfo {author} {\bibfnamefont {Y.}~\bibnamefont {Choi}}, \bibinfo {author} {\bibfnamefont {H.~T.}\ \bibnamefont {Lam}},\ and\ \bibinfo {author} {\bibfnamefont {S.-H.}\ \bibnamefont {Shao}},\ }\href {https://doi.org/10.1103/PhysRevLett.129.161601} {\bibfield  {journal} {\bibinfo  {journal} {Phys. Rev. Lett.}\ }\textbf {\bibinfo {volume} {129}},\ \bibinfo {pages} {161601} (\bibinfo {year} {2022})},\ \Eprint {https://arxiv.org/abs/2205.05086} {arXiv:2205.05086 [hep-th]} \BibitemShut {NoStop}%
\bibitem [{\citenamefont {Cordova}\ and\ \citenamefont {Ohmori}(2023)}]{Cordova:2022ieu}%
  \BibitemOpen
  \bibfield  {author} {\bibinfo {author} {\bibfnamefont {C.}~\bibnamefont {Cordova}}\ and\ \bibinfo {author} {\bibfnamefont {K.}~\bibnamefont {Ohmori}},\ }\href {https://doi.org/10.1103/PhysRevX.13.011034} {\bibfield  {journal} {\bibinfo  {journal} {Phys. Rev. X}\ }\textbf {\bibinfo {volume} {13}},\ \bibinfo {pages} {011034} (\bibinfo {year} {2023})},\ \Eprint {https://arxiv.org/abs/2205.06243} {arXiv:2205.06243 [hep-th]} \BibitemShut {NoStop}%
\bibitem [{\citenamefont {Cordova}\ \emph {et~al.}(2025)\citenamefont {Cordova}, \citenamefont {Hong},\ and\ \citenamefont {Koren}}]{Cordova:2024ypu}%
  \BibitemOpen
  \bibfield  {author} {\bibinfo {author} {\bibfnamefont {C.}~\bibnamefont {Cordova}}, \bibinfo {author} {\bibfnamefont {S.}~\bibnamefont {Hong}},\ and\ \bibinfo {author} {\bibfnamefont {S.}~\bibnamefont {Koren}},\ }\href {https://doi.org/10.1103/PhysRevX.15.031011} {\bibfield  {journal} {\bibinfo  {journal} {Phys. Rev. X}\ }\textbf {\bibinfo {volume} {15}},\ \bibinfo {pages} {031011} (\bibinfo {year} {2025})},\ \Eprint {https://arxiv.org/abs/2402.12453} {arXiv:2402.12453 [hep-ph]} \BibitemShut {NoStop}%
\bibitem [{\citenamefont {Delgado}\ and\ \citenamefont {Koren}(2025)}]{Delgado:2024pcv}%
  \BibitemOpen
  \bibfield  {author} {\bibinfo {author} {\bibfnamefont {A.}~\bibnamefont {Delgado}}\ and\ \bibinfo {author} {\bibfnamefont {S.}~\bibnamefont {Koren}},\ }\href {https://doi.org/10.1007/JHEP02(2025)178} {\bibfield  {journal} {\bibinfo  {journal} {J. High Energy Phys.}\ }\textbf {\bibinfo {volume} {2025}}\bibfield  {number} {\bibinfo  {number} { (02)},\ \bibinfo {pages} {178}},\ }\Eprint {https://arxiv.org/abs/2412.05362} {arXiv:2412.05362 [hep-ph]} \BibitemShut {NoStop}%
\bibitem [{\citenamefont {Liang}\ and\ \citenamefont {Yanagida}(2025)}]{Liang:2025dkm}%
  \BibitemOpen
  \bibfield  {author} {\bibinfo {author} {\bibfnamefont {Q.}~\bibnamefont {Liang}}\ and\ \bibinfo {author} {\bibfnamefont {T.~T.}\ \bibnamefont {Yanagida}},\ }\href {https://doi.org/10.1016/j.physletb.2025.139706} {\bibfield  {journal} {\bibinfo  {journal} {Phys. Lett. B}\ }\textbf {\bibinfo {volume} {868}},\ \bibinfo {pages} {139706} (\bibinfo {year} {2025})},\ \Eprint {https://arxiv.org/abs/2505.05142} {arXiv:2505.05142 [hep-ph]} \BibitemShut {NoStop}%
\bibitem [{\citenamefont {Kobayashi}\ \emph {et~al.}(2026{\natexlab{a}})\citenamefont {Kobayashi}, \citenamefont {Otsuka}, \citenamefont {Tanimoto},\ and\ \citenamefont {Yanagida}}]{Kobayashi:2025rpx}%
  \BibitemOpen
  \bibfield  {author} {\bibinfo {author} {\bibfnamefont {T.}~\bibnamefont {Kobayashi}}, \bibinfo {author} {\bibfnamefont {H.}~\bibnamefont {Otsuka}}, \bibinfo {author} {\bibfnamefont {M.}~\bibnamefont {Tanimoto}},\ and\ \bibinfo {author} {\bibfnamefont {T.~T.}\ \bibnamefont {Yanagida}},\ }\href {https://doi.org/10.1103/f7bw-qlgs} {\bibfield  {journal} {\bibinfo  {journal} {Phys. Rev. D}\ }\textbf {\bibinfo {volume} {113}},\ \bibinfo {pages} {095034} (\bibinfo {year} {2026}{\natexlab{a}})},\ \Eprint {https://arxiv.org/abs/2510.01680} {arXiv:2510.01680 [hep-ph]} \BibitemShut {NoStop}%
\bibitem [{\citenamefont {Hamada}(2026)}]{Hamada:2026sui}%
  \BibitemOpen
  \bibfield  {author} {\bibinfo {author} {\bibfnamefont {Y.}~\bibnamefont {Hamada}},\ }\href@noop {} {\bibinfo {title} {{A non-invertible Fibonacci selection rule for two-Higgs-doublet models}}} (\bibinfo {year} {2026}),\ \Eprint {https://arxiv.org/abs/2610.06014} {arXiv:2610.06014 [hep-ph]} \BibitemShut {NoStop}%
\bibitem [{\citenamefont {Kobayashi}\ \emph {et~al.}(2026{\natexlab{b}})\citenamefont {Kobayashi}, \citenamefont {Otsuka}, \citenamefont {Tanimoto},\ and\ \citenamefont {Yamamoto}}]{Kobayashi:2026msq}%
  \BibitemOpen
  \bibfield  {author} {\bibinfo {author} {\bibfnamefont {T.}~\bibnamefont {Kobayashi}}, \bibinfo {author} {\bibfnamefont {H.}~\bibnamefont {Otsuka}}, \bibinfo {author} {\bibfnamefont {M.}~\bibnamefont {Tanimoto}},\ and\ \bibinfo {author} {\bibfnamefont {K.}~\bibnamefont {Yamamoto}},\ }\href@noop {} {\bibinfo {title} {{Textures of dimension-six operators in the SMEFT with non-invertible selection rules}}} (\bibinfo {year} {2026}{\natexlab{b}}),\ \Eprint {https://arxiv.org/abs/2608.21707} {arXiv:2608.21707 [hep-ph]} \BibitemShut {NoStop}%
\bibitem [{\citenamefont {Kobayashi}\ and\ \citenamefont {Otsuka}(2025)}]{Kobayashi:2025wty}%
  \BibitemOpen
  \bibfield  {author} {\bibinfo {author} {\bibfnamefont {T.}~\bibnamefont {Kobayashi}}\ and\ \bibinfo {author} {\bibfnamefont {H.}~\bibnamefont {Otsuka}},\ }\href@noop {} {\bibinfo {title} {{Generalized CP from non-invertible selection rules}}} (\bibinfo {year} {2025}),\ \Eprint {https://arxiv.org/abs/2512.16376} {arXiv:2512.16376 [hep-ph]} \BibitemShut {NoStop}%
\bibitem [{\citenamefont {Tong}(2017)}]{Tong:2017oea}%
  \BibitemOpen
  \bibfield  {author} {\bibinfo {author} {\bibfnamefont {D.}~\bibnamefont {Tong}},\ }\href {https://doi.org/10.1007/JHEP07(2017)104} {\bibfield  {journal} {\bibinfo  {journal} {J. High Energy Phys.}\ }\textbf {\bibinfo {volume} {2017}}\bibfield  {number} {\bibinfo  {number} { (07)},\ \bibinfo {pages} {104}},\ }\Eprint {https://arxiv.org/abs/1705.01853} {arXiv:1705.01853 [hep-th]} \BibitemShut {NoStop}%
\bibitem [{\citenamefont {Brister}\ \emph {et~al.}(2026)\citenamefont {Brister}, \citenamefont {Long}, \citenamefont {Ran}, \citenamefont {Shahzad}, \citenamefont {Sun},\ and\ \citenamefont {Zou}}]{Brister:2025him}%
  \BibitemOpen
  \bibfield  {author} {\bibinfo {author} {\bibfnamefont {J.}~\bibnamefont {Brister}}, \bibinfo {author} {\bibfnamefont {B.}~\bibnamefont {Long}}, \bibinfo {author} {\bibfnamefont {L.}~\bibnamefont {Ran}}, \bibinfo {author} {\bibfnamefont {M.}~\bibnamefont {Shahzad}}, \bibinfo {author} {\bibfnamefont {Z.}~\bibnamefont {Sun}},\ and\ \bibinfo {author} {\bibfnamefont {Y.}~\bibnamefont {Zou}},\ }\href {https://doi.org/10.1007/JHEP03(2026)205} {\bibfield  {journal} {\bibinfo  {journal} {J. High Energy Phys.}\ }\textbf {\bibinfo {volume} {2026}}\bibfield  {number} {\bibinfo  {number} { (03)},\ \bibinfo {pages} {205}},\ }\Eprint {https://arxiv.org/abs/2510.26281} {arXiv:2510.26281 [hep-ph]} \BibitemShut {NoStop}%
\bibitem [{\citenamefont {Witten}(1979)}]{Witten:1979ey}%
  \BibitemOpen
  \bibfield  {author} {\bibinfo {author} {\bibfnamefont {E.}~\bibnamefont {Witten}},\ }\href {https://doi.org/10.1016/0370-2693(79)90838-4} {\bibfield  {journal} {\bibinfo  {journal} {Phys. Lett. B}\ }\textbf {\bibinfo {volume} {86}},\ \bibinfo {pages} {283} (\bibinfo {year} {1979})}\BibitemShut {NoStop}%
\bibitem [{\citenamefont {Aoki}\ \emph {et~al.}(2009)\citenamefont {Aoki}, \citenamefont {Kanemura}, \citenamefont {Tsumura},\ and\ \citenamefont {Yagyu}}]{Aoki:2009ha}%
  \BibitemOpen
  \bibfield  {author} {\bibinfo {author} {\bibfnamefont {M.}~\bibnamefont {Aoki}}, \bibinfo {author} {\bibfnamefont {S.}~\bibnamefont {Kanemura}}, \bibinfo {author} {\bibfnamefont {K.}~\bibnamefont {Tsumura}},\ and\ \bibinfo {author} {\bibfnamefont {K.}~\bibnamefont {Yagyu}},\ }\href {https://doi.org/10.1103/PhysRevD.80.015017} {\bibfield  {journal} {\bibinfo  {journal} {Phys. Rev. D}\ }\textbf {\bibinfo {volume} {80}},\ \bibinfo {pages} {015017} (\bibinfo {year} {2009})},\ \Eprint {https://arxiv.org/abs/0902.4665} {arXiv:0902.4665 [hep-ph]} \BibitemShut {NoStop}%
\bibitem [{\citenamefont {Gaiotto}\ \emph {et~al.}(2015)\citenamefont {Gaiotto}, \citenamefont {Kapustin}, \citenamefont {Seiberg},\ and\ \citenamefont {Willett}}]{Gaiotto:2014kfa}%
  \BibitemOpen
  \bibfield  {author} {\bibinfo {author} {\bibfnamefont {D.}~\bibnamefont {Gaiotto}}, \bibinfo {author} {\bibfnamefont {A.}~\bibnamefont {Kapustin}}, \bibinfo {author} {\bibfnamefont {N.}~\bibnamefont {Seiberg}},\ and\ \bibinfo {author} {\bibfnamefont {B.}~\bibnamefont {Willett}},\ }\href {https://doi.org/10.1007/JHEP02(2015)172} {\bibfield  {journal} {\bibinfo  {journal} {J. High Energy Phys.}\ }\textbf {\bibinfo {volume} {2015}}\bibfield  {number} {\bibinfo  {number} { (02)},\ \bibinfo {pages} {172}},\ }\Eprint {https://arxiv.org/abs/1412.5148} {arXiv:1412.5148 [hep-th]} \BibitemShut {NoStop}%
\bibitem [{\citenamefont {Ecker}\ \emph {et~al.}(1987)\citenamefont {Ecker}, \citenamefont {Grimus},\ and\ \citenamefont {Neufeld}}]{Ecker:1987qp}%
  \BibitemOpen
  \bibfield  {author} {\bibinfo {author} {\bibfnamefont {G.}~\bibnamefont {Ecker}}, \bibinfo {author} {\bibfnamefont {W.}~\bibnamefont {Grimus}},\ and\ \bibinfo {author} {\bibfnamefont {H.}~\bibnamefont {Neufeld}},\ }\href {https://doi.org/10.1088/0305-4470/20/12/010} {\bibfield  {journal} {\bibinfo  {journal} {J. Phys. A}\ }\textbf {\bibinfo {volume} {20}},\ \bibinfo {pages} {L807} (\bibinfo {year} {1987})}\BibitemShut {NoStop}%
\bibitem [{\citenamefont {Fujikawa}(1979)}]{Fujikawa:1979ay}%
  \BibitemOpen
  \bibfield  {author} {\bibinfo {author} {\bibfnamefont {K.}~\bibnamefont {Fujikawa}},\ }\href {https://doi.org/10.1103/PhysRevLett.42.1195} {\bibfield  {journal} {\bibinfo  {journal} {Phys. Rev. Lett.}\ }\textbf {\bibinfo {volume} {42}},\ \bibinfo {pages} {1195} (\bibinfo {year} {1979})}\BibitemShut {NoStop}%
\bibitem [{\citenamefont {Hsin}\ \emph {et~al.}(2019)\citenamefont {Hsin}, \citenamefont {Lam},\ and\ \citenamefont {Seiberg}}]{Hsin:2018vcg}%
  \BibitemOpen
  \bibfield  {author} {\bibinfo {author} {\bibfnamefont {P.-S.}\ \bibnamefont {Hsin}}, \bibinfo {author} {\bibfnamefont {H.~T.}\ \bibnamefont {Lam}},\ and\ \bibinfo {author} {\bibfnamefont {N.}~\bibnamefont {Seiberg}},\ }\href {https://doi.org/10.21468/SciPostPhys.6.3.039} {\bibfield  {journal} {\bibinfo  {journal} {SciPost Phys.}\ }\textbf {\bibinfo {volume} {6}},\ \bibinfo {pages} {039} (\bibinfo {year} {2019})},\ \Eprint {https://arxiv.org/abs/1812.04716} {arXiv:1812.04716 [hep-th]} \BibitemShut {NoStop}%
\bibitem [{\citenamefont {Seiberg}\ and\ \citenamefont {Witten}(2016)}]{Seiberg:2016rsg}%
  \BibitemOpen
  \bibfield  {author} {\bibinfo {author} {\bibfnamefont {N.}~\bibnamefont {Seiberg}}\ and\ \bibinfo {author} {\bibfnamefont {E.}~\bibnamefont {Witten}},\ }\href {https://doi.org/10.1093/ptep/ptw083} {\bibfield  {journal} {\bibinfo  {journal} {PTEP}\ }\textbf {\bibinfo {volume} {2016}},\ \bibinfo {pages} {12C101} (\bibinfo {year} {2016})},\ \Eprint {https://arxiv.org/abs/1602.04251} {arXiv:1602.04251 [cond-mat.str-el]} \BibitemShut {NoStop}%
\bibitem [{\citenamefont {'t~Hooft}(1976)}]{tHooft:1976rip}%
  \BibitemOpen
  \bibfield  {author} {\bibinfo {author} {\bibfnamefont {G.}~\bibnamefont {'t~Hooft}},\ }\href {https://doi.org/10.1103/PhysRevLett.37.8} {\bibfield  {journal} {\bibinfo  {journal} {Phys. Rev. Lett.}\ }\textbf {\bibinfo {volume} {37}},\ \bibinfo {pages} {8} (\bibinfo {year} {1976})}\BibitemShut {NoStop}%
\bibitem [{\citenamefont {Navas}\ \emph {et~al.}(2024)\citenamefont {Navas} \emph {et~al.}}]{ParticleDataGroup:2024cfk}%
  \BibitemOpen
  \bibfield  {author} {\bibinfo {author} {\bibfnamefont {S.}~\bibnamefont {Navas}} \emph {et~al.} (\bibinfo {collaboration} {Particle Data Group}),\ }\href {https://doi.org/10.1103/PhysRevD.110.030001} {\bibfield  {journal} {\bibinfo  {journal} {Phys. Rev. D}\ }\textbf {\bibinfo {volume} {110}},\ \bibinfo {pages} {030001} (\bibinfo {year} {2024})}\BibitemShut {NoStop}%
\bibitem [{\citenamefont {Alonso}\ \emph {et~al.}(2026)\citenamefont {Alonso}, \citenamefont {Chadha-Day}, \citenamefont {Dimakou}, \citenamefont {Ha},\ and\ \citenamefont {Khoze}}]{Alonso:2026vnr}%
  \BibitemOpen
  \bibfield  {author} {\bibinfo {author} {\bibfnamefont {R.}~\bibnamefont {Alonso}}, \bibinfo {author} {\bibfnamefont {F.}~\bibnamefont {Chadha-Day}}, \bibinfo {author} {\bibfnamefont {D.}~\bibnamefont {Dimakou}}, \bibinfo {author} {\bibfnamefont {Y.}~\bibnamefont {Ha}},\ and\ \bibinfo {author} {\bibfnamefont {V.~V.}\ \bibnamefont {Khoze}},\ }\href@noop {} {\  (\bibinfo {year} {2026})},\ \Eprint {https://arxiv.org/abs/2606.20319} {arXiv:2606.20319 [hep-ph]} \BibitemShut {NoStop}%
\bibitem [{\citenamefont {Grilli~di Cortona}\ \emph {et~al.}(2016)\citenamefont {Grilli~di Cortona}, \citenamefont {Hardy}, \citenamefont {Pardo~Vega},\ and\ \citenamefont {Villadoro}}]{GrillidiCortona:2015jxo}%
  \BibitemOpen
  \bibfield  {author} {\bibinfo {author} {\bibfnamefont {G.}~\bibnamefont {Grilli~di Cortona}}, \bibinfo {author} {\bibfnamefont {E.}~\bibnamefont {Hardy}}, \bibinfo {author} {\bibfnamefont {J.}~\bibnamefont {Pardo~Vega}},\ and\ \bibinfo {author} {\bibfnamefont {G.}~\bibnamefont {Villadoro}},\ }\href {https://doi.org/10.1007/JHEP01(2016)034} {\bibfield  {journal} {\bibinfo  {journal} {J. High Energy Phys.}\ }\textbf {\bibinfo {volume} {2016}}\bibfield  {number} {\bibinfo  {number} { (01)},\ \bibinfo {pages} {034}},\ }\Eprint {https://arxiv.org/abs/1511.02867} {arXiv:1511.02867 [hep-ph]} \BibitemShut {NoStop}%
\bibitem [{\citenamefont {Di~Vecchia}\ \emph {et~al.}(2017)\citenamefont {Di~Vecchia}, \citenamefont {Rossi}, \citenamefont {Veneziano},\ and\ \citenamefont {Yankielowicz}}]{DiVecchia:2017xpu}%
  \BibitemOpen
  \bibfield  {author} {\bibinfo {author} {\bibfnamefont {P.}~\bibnamefont {Di~Vecchia}}, \bibinfo {author} {\bibfnamefont {G.}~\bibnamefont {Rossi}}, \bibinfo {author} {\bibfnamefont {G.}~\bibnamefont {Veneziano}},\ and\ \bibinfo {author} {\bibfnamefont {S.}~\bibnamefont {Yankielowicz}},\ }\href {https://doi.org/10.1007/JHEP12(2017)104} {\bibfield  {journal} {\bibinfo  {journal} {J. High Energy Phys.}\ }\textbf {\bibinfo {volume} {2017}}\bibfield  {number} {\bibinfo  {number} { (12)},\ \bibinfo {pages} {104}},\ }\Eprint {https://arxiv.org/abs/1709.00731} {arXiv:1709.00731 [hep-th]} \BibitemShut {NoStop}%
\bibitem [{\citenamefont {Eto}\ \emph {et~al.}(2020)\citenamefont {Eto}, \citenamefont {Hamada},\ and\ \citenamefont {Nitta}}]{Eto:2020opf}%
  \BibitemOpen
  \bibfield  {author} {\bibinfo {author} {\bibfnamefont {M.}~\bibnamefont {Eto}}, \bibinfo {author} {\bibfnamefont {Y.}~\bibnamefont {Hamada}},\ and\ \bibinfo {author} {\bibfnamefont {M.}~\bibnamefont {Nitta}},\ }\href {https://doi.org/10.1103/PhysRevD.102.105018} {\bibfield  {journal} {\bibinfo  {journal} {Phys. Rev. D}\ }\textbf {\bibinfo {volume} {102}},\ \bibinfo {pages} {105018} (\bibinfo {year} {2020})},\ \Eprint {https://arxiv.org/abs/2007.15587} {arXiv:2007.15587 [hep-th]} \BibitemShut {NoStop}%
\bibitem [{\citenamefont {Csaki}\ \emph {et~al.}(2010)\citenamefont {Csaki}, \citenamefont {Shirman},\ and\ \citenamefont {Terning}}]{Csaki:2010rv}%
  \BibitemOpen
  \bibfield  {author} {\bibinfo {author} {\bibfnamefont {C.}~\bibnamefont {Csaki}}, \bibinfo {author} {\bibfnamefont {Y.}~\bibnamefont {Shirman}},\ and\ \bibinfo {author} {\bibfnamefont {J.}~\bibnamefont {Terning}},\ }\href {https://doi.org/10.1103/PhysRevD.81.125028} {\bibfield  {journal} {\bibinfo  {journal} {Phys. Rev. D}\ }\textbf {\bibinfo {volume} {81}},\ \bibinfo {pages} {125028} (\bibinfo {year} {2010})},\ \Eprint {https://arxiv.org/abs/1003.0448} {arXiv:1003.0448 [hep-th]} \BibitemShut {NoStop}%
\bibitem [{\citenamefont {Glashow}\ and\ \citenamefont {Weinberg}(1977)}]{Glashow:1976nt}%
  \BibitemOpen
  \bibfield  {author} {\bibinfo {author} {\bibfnamefont {S.~L.}\ \bibnamefont {Glashow}}\ and\ \bibinfo {author} {\bibfnamefont {S.}~\bibnamefont {Weinberg}},\ }\href {https://doi.org/10.1103/PhysRevD.15.1958} {\bibfield  {journal} {\bibinfo  {journal} {Phys. Rev. D}\ }\textbf {\bibinfo {volume} {15}},\ \bibinfo {pages} {1958} (\bibinfo {year} {1977})}\BibitemShut {NoStop}%
\bibitem [{\citenamefont {Ferreira}\ and\ \citenamefont {Silva}(2011)}]{Ferreira:2010ir}%
  \BibitemOpen
  \bibfield  {author} {\bibinfo {author} {\bibfnamefont {P.~M.}\ \bibnamefont {Ferreira}}\ and\ \bibinfo {author} {\bibfnamefont {J.~P.}\ \bibnamefont {Silva}},\ }\href {https://doi.org/10.1103/PhysRevD.83.065026} {\bibfield  {journal} {\bibinfo  {journal} {Phys. Rev. D}\ }\textbf {\bibinfo {volume} {83}},\ \bibinfo {pages} {065026} (\bibinfo {year} {2011})},\ \Eprint {https://arxiv.org/abs/1012.2874} {arXiv:1012.2874 [hep-ph]} \BibitemShut {NoStop}%
\bibitem [{\citenamefont {Gunion}\ and\ \citenamefont {Haber}(2003)}]{Gunion:2002zf}%
  \BibitemOpen
  \bibfield  {author} {\bibinfo {author} {\bibfnamefont {J.~F.}\ \bibnamefont {Gunion}}\ and\ \bibinfo {author} {\bibfnamefont {H.~E.}\ \bibnamefont {Haber}},\ }\href {https://doi.org/10.1103/PhysRevD.67.075019} {\bibfield  {journal} {\bibinfo  {journal} {Phys. Rev. D}\ }\textbf {\bibinfo {volume} {67}},\ \bibinfo {pages} {075019} (\bibinfo {year} {2003})},\ \Eprint {https://arxiv.org/abs/hep-ph/0207010} {arXiv:hep-ph/0207010} \BibitemShut {NoStop}%
\bibitem [{\citenamefont {Battye}\ \emph {et~al.}(2011)\citenamefont {Battye}, \citenamefont {Brawn},\ and\ \citenamefont {Pilaftsis}}]{Battye:2011jj}%
  \BibitemOpen
  \bibfield  {author} {\bibinfo {author} {\bibfnamefont {R.~A.}\ \bibnamefont {Battye}}, \bibinfo {author} {\bibfnamefont {G.~D.}\ \bibnamefont {Brawn}},\ and\ \bibinfo {author} {\bibfnamefont {A.}~\bibnamefont {Pilaftsis}},\ }\href {https://doi.org/10.1007/JHEP08(2011)020} {\bibfield  {journal} {\bibinfo  {journal} {J. High Energy Phys.}\ }\textbf {\bibinfo {volume} {2011}}\bibfield  {number} {\bibinfo  {number} { (08)},\ \bibinfo {pages} {020}},\ }\Eprint {https://arxiv.org/abs/1106.3482} {arXiv:1106.3482 [hep-ph]} \BibitemShut {NoStop}%
\bibitem [{\citenamefont {Dermisek}\ and\ \citenamefont {Hermanek}(2024)}]{Dermisek:2024ohe}%
  \BibitemOpen
  \bibfield  {author} {\bibinfo {author} {\bibfnamefont {R.}~\bibnamefont {Dermisek}}\ and\ \bibinfo {author} {\bibfnamefont {K.}~\bibnamefont {Hermanek}},\ }\href {https://doi.org/10.1103/PhysRevD.110.035026} {\bibfield  {journal} {\bibinfo  {journal} {Phys. Rev. D}\ }\textbf {\bibinfo {volume} {110}},\ \bibinfo {pages} {035026} (\bibinfo {year} {2024})},\ \Eprint {https://arxiv.org/abs/2405.20511} {arXiv:2405.20511 [hep-ph]} \BibitemShut {NoStop}%
\bibitem [{\citenamefont {Branco}\ \emph {et~al.}(1996)\citenamefont {Branco}, \citenamefont {Grimus},\ and\ \citenamefont {Lavoura}}]{Branco:1996bq}%
  \BibitemOpen
  \bibfield  {author} {\bibinfo {author} {\bibfnamefont {G.~C.}\ \bibnamefont {Branco}}, \bibinfo {author} {\bibfnamefont {W.}~\bibnamefont {Grimus}},\ and\ \bibinfo {author} {\bibfnamefont {L.}~\bibnamefont {Lavoura}},\ }\href {https://doi.org/10.1016/0370-2693(96)00494-7} {\bibfield  {journal} {\bibinfo  {journal} {Phys. Lett. B}\ }\textbf {\bibinfo {volume} {380}},\ \bibinfo {pages} {119} (\bibinfo {year} {1996})},\ \Eprint {https://arxiv.org/abs/hep-ph/9601383} {arXiv:hep-ph/9601383} \BibitemShut {NoStop}%
\bibitem [{\citenamefont {Nebot}\ \emph {et~al.}(2019)\citenamefont {Nebot}, \citenamefont {Botella},\ and\ \citenamefont {Branco}}]{Nebot:2018nqn}%
  \BibitemOpen
  \bibfield  {author} {\bibinfo {author} {\bibfnamefont {M.}~\bibnamefont {Nebot}}, \bibinfo {author} {\bibfnamefont {F.~J.}\ \bibnamefont {Botella}},\ and\ \bibinfo {author} {\bibfnamefont {G.~C.}\ \bibnamefont {Branco}},\ }\href {https://doi.org/10.1140/epjc/s10052-019-7221-6} {\bibfield  {journal} {\bibinfo  {journal} {Eur. Phys. J. C}\ }\textbf {\bibinfo {volume} {79}},\ \bibinfo {pages} {711} (\bibinfo {year} {2019})},\ \Eprint {https://arxiv.org/abs/1808.00493} {arXiv:1808.00493 [hep-ph]} \BibitemShut {NoStop}%
\bibitem [{\citenamefont {Ferro-Hernandez}\ \emph {et~al.}(2025)\citenamefont {Ferro-Hernandez}, \citenamefont {Morisi},\ and\ \citenamefont {Peinado}}]{Ferro-Hernandez:2024snl}%
  \BibitemOpen
  \bibfield  {author} {\bibinfo {author} {\bibfnamefont {R.}~\bibnamefont {Ferro-Hernandez}}, \bibinfo {author} {\bibfnamefont {S.}~\bibnamefont {Morisi}},\ and\ \bibinfo {author} {\bibfnamefont {E.}~\bibnamefont {Peinado}},\ }\href {https://doi.org/10.1103/PhysRevD.111.073009} {\bibfield  {journal} {\bibinfo  {journal} {Phys. Rev. D}\ }\textbf {\bibinfo {volume} {111}},\ \bibinfo {pages} {073009} (\bibinfo {year} {2025})},\ \Eprint {https://arxiv.org/abs/2407.18161} {arXiv:2407.18161 [hep-ph]} \BibitemShut {NoStop}%
\bibitem [{\citenamefont {Abel}\ \emph {et~al.}(2020)\citenamefont {Abel} \emph {et~al.}}]{Abel:2020pzs}%
  \BibitemOpen
  \bibfield  {author} {\bibinfo {author} {\bibfnamefont {C.}~\bibnamefont {Abel}} \emph {et~al.},\ }\href {https://doi.org/10.1103/PhysRevLett.124.081803} {\bibfield  {journal} {\bibinfo  {journal} {Phys. Rev. Lett.}\ }\textbf {\bibinfo {volume} {124}},\ \bibinfo {pages} {081803} (\bibinfo {year} {2020})},\ \Eprint {https://arxiv.org/abs/2001.11966} {arXiv:2001.11966 [hep-ex]} \BibitemShut {NoStop}%
\bibitem [{\citenamefont {Barr}\ and\ \citenamefont {Zee}(1990)}]{Barr:1990vd}%
  \BibitemOpen
  \bibfield  {author} {\bibinfo {author} {\bibfnamefont {S.~M.}\ \bibnamefont {Barr}}\ and\ \bibinfo {author} {\bibfnamefont {A.}~\bibnamefont {Zee}},\ }\href {https://doi.org/10.1103/PhysRevLett.65.21} {\bibfield  {journal} {\bibinfo  {journal} {Phys. Rev. Lett.}\ }\textbf {\bibinfo {volume} {65}},\ \bibinfo {pages} {21} (\bibinfo {year} {1990})},\ \bibinfo {note} {[Erratum: Phys.Rev.Lett. 65, 2920 (1990)]}\BibitemShut {NoStop}%
\bibitem [{\citenamefont {Roussy}\ \emph {et~al.}(2023)\citenamefont {Roussy} \emph {et~al.}}]{Roussy:2022cmp}%
  \BibitemOpen
  \bibfield  {author} {\bibinfo {author} {\bibfnamefont {T.~S.}\ \bibnamefont {Roussy}} \emph {et~al.},\ }\href {https://doi.org/10.1126/science.adg4084} {\bibfield  {journal} {\bibinfo  {journal} {Science}\ }\textbf {\bibinfo {volume} {381}},\ \bibinfo {pages} {adg4084} (\bibinfo {year} {2023})},\ \Eprint {https://arxiv.org/abs/2212.11841} {arXiv:2212.11841 [physics.atom-ph]} \BibitemShut {NoStop}%
\bibitem [{\citenamefont {'t~Hooft}(1980)}]{tHooft:1979rat}%
  \BibitemOpen
  \bibfield  {author} {\bibinfo {author} {\bibfnamefont {G.}~\bibnamefont {'t~Hooft}},\ }\href {https://doi.org/10.1007/978-1-4684-7571-5_9} {\bibfield  {journal} {\bibinfo  {journal} {NATO Sci. Ser. B}\ }\textbf {\bibinfo {volume} {59}},\ \bibinfo {pages} {135} (\bibinfo {year} {1980})}\BibitemShut {NoStop}%
\bibitem [{\citenamefont {Weinberg}(1979)}]{Weinberg:1979sa}%
  \BibitemOpen
  \bibfield  {author} {\bibinfo {author} {\bibfnamefont {S.}~\bibnamefont {Weinberg}},\ }\href {https://doi.org/10.1103/PhysRevLett.43.1566} {\bibfield  {journal} {\bibinfo  {journal} {Phys. Rev. Lett.}\ }\textbf {\bibinfo {volume} {43}},\ \bibinfo {pages} {1566} (\bibinfo {year} {1979})}\BibitemShut {NoStop}%
\bibitem [{\citenamefont {Eguchi}\ \emph {et~al.}(1980)\citenamefont {Eguchi}, \citenamefont {Gilkey},\ and\ \citenamefont {Hanson}}]{Eguchi:1980jx}%
  \BibitemOpen
  \bibfield  {author} {\bibinfo {author} {\bibfnamefont {T.}~\bibnamefont {Eguchi}}, \bibinfo {author} {\bibfnamefont {P.~B.}\ \bibnamefont {Gilkey}},\ and\ \bibinfo {author} {\bibfnamefont {A.~J.}\ \bibnamefont {Hanson}},\ }\href {https://doi.org/10.1016/0370-1573(80)90130-1} {\bibfield  {journal} {\bibinfo  {journal} {Phys. Rept.}\ }\textbf {\bibinfo {volume} {66}},\ \bibinfo {pages} {213} (\bibinfo {year} {1980})}\BibitemShut {NoStop}%
\bibitem [{\citenamefont {Witten}(1989)}]{Witten:1988hf}%
  \BibitemOpen
  \bibfield  {author} {\bibinfo {author} {\bibfnamefont {E.}~\bibnamefont {Witten}},\ }\href {https://doi.org/10.1007/BF01217730} {\bibfield  {journal} {\bibinfo  {journal} {Commun. Math. Phys.}\ }\textbf {\bibinfo {volume} {121}},\ \bibinfo {pages} {351} (\bibinfo {year} {1989})}\BibitemShut {NoStop}%
\bibitem [{\citenamefont {Witten}(2016)}]{Witten:2015aba}%
  \BibitemOpen
  \bibfield  {author} {\bibinfo {author} {\bibfnamefont {E.}~\bibnamefont {Witten}},\ }\href {https://doi.org/10.1103/RevModPhys.88.035001} {\bibfield  {journal} {\bibinfo  {journal} {Rev. Mod. Phys.}\ }\textbf {\bibinfo {volume} {88}},\ \bibinfo {pages} {035001} (\bibinfo {year} {2016})},\ \Eprint {https://arxiv.org/abs/1508.04715} {arXiv:1508.04715 [cond-mat.mes-hall]} \BibitemShut {NoStop}%
\bibitem [{\citenamefont {Cheng}\ \emph {et~al.}(2023)\citenamefont {Cheng}, \citenamefont {Hsin},\ and\ \citenamefont {Jian}}]{Cheng:2022nji}%
  \BibitemOpen
  \bibfield  {author} {\bibinfo {author} {\bibfnamefont {M.}~\bibnamefont {Cheng}}, \bibinfo {author} {\bibfnamefont {P.-S.}\ \bibnamefont {Hsin}},\ and\ \bibinfo {author} {\bibfnamefont {C.-M.}\ \bibnamefont {Jian}},\ }\href {https://doi.org/10.21468/SciPostPhys.14.5.100} {\bibfield  {journal} {\bibinfo  {journal} {SciPost Phys.}\ }\textbf {\bibinfo {volume} {14}},\ \bibinfo {pages} {100} (\bibinfo {year} {2023})},\ \Eprint {https://arxiv.org/abs/2205.15347} {arXiv:2205.15347 [cond-mat.str-el]} \BibitemShut {NoStop}%
\end{thebibliography}%

\end{document}